%% file: main.tex
\documentclass[reprint,superscriptaddress,amsmath,amssymb,aps,pra,floatfix]{revtex4-2}
\usepackage{lmodern}
\usepackage{graphicx,xcolor,etoolbox}
\usepackage[sectionbib]{bibunits}
\usepackage{hyperref}
\usepackage[acronym,nomain]{glossaries}
\setacronymstyle{long-short}
\glsdisablehyper
\definecolor{crossrefcolor}{cmyk}{0,0.7,0.5,0.5}
\definecolor{citationcolor}{rgb}{.01,.02,.29}
\definecolor{urlcolor}{rgb}{0,.4,0}
\hypersetup{colorlinks=true,linkcolor=crossrefcolor,citecolor=citationcolor,
  filecolor=crossrefcolor,urlcolor=urlcolor,pdfborder={0 0 0},pdfstartview=Fit}
\renewcommand{\doi}[1]{\href{https://doi.org/#1}{doi:\nolinkurl{#1}}}

\setkeys{Gin}{width=\linewidth,height=\textheight,keepaspectratio}

\input{manuscript-unicode}
\input{frontmatter}

\ifdefined\StandalonePaper
  \usepackage{xr}[2024/12/22]
\fi
\ifdefined\StandaloneSupplement
  \usepackage{xr}[2024/12/22]
\fi
\makeatletter
\renewcommand{\@bibunitname}{\jobname-bu\the\@bibunitauxcnt}
\patchcmd{\NAT@bibsetnum}{LastBibItem}{LastBibItem-\@bibunitname}{}{}
\patchcmd{\endthebibliography}{LastBibItem}{LastBibItem-\@bibunitname}{}{}
\newcommand{\arxivbibunit}{\the\@bibunitauxcnt}
\newcommand{\paperbibliography}{\putbib}
\IfFileExists{\jobname.bbl}{%
  \let\auto@bib@innerbib\@empty
  \renewcommand{\paperbibliography}{\@startbibunitorrelax\input{\jobname.bbl}}%
}{%
  \defaultbibliographystyle{new}%
  \defaultbibliography{Resonator}%
}
\makeatother

\newcommand{\supplementnumbering}{%
  \setcounter{section}{0}%
  \setcounter{figure}{0}%
  \setcounter{table}{0}%
  \setcounter{equation}{0}%
  \renewcommand{\thesection}{S\arabic{section}}%
  \renewcommand{\thefigure}{S\arabic{figure}}%
  \renewcommand{\thetable}{S\arabic{table}}%
  \renewcommand{\theequation}{S\arabic{equation}}%
  \renewcommand{\theHsection}{supp.\arabic{section}}%
  \renewcommand{\theHfigure}{supp.\arabic{figure}}%
  \renewcommand{\theHtable}{supp.\arabic{table}}%
  \renewcommand{\theHequation}{supp.\arabic{equation}}%
  \renewcommand{\bibnumfmt}[1]{[S##1]}%
  \renewcommand{\citenumfont}[1]{S##1}%
}

\begin{document}
\paperauthors
\ifdefined\StandaloneSupplement
  \title{Supporting Information for \papertitle}
  \maketitle
\else
  \title{\papertitle}
  \paperabstract
  \maketitle
  \glsresetall
  \begin{bibunit}
    \input{manuscript-body}

    \paperbibliography
  \end{bibunit}
\fi

\ifdefined\StandalonePaper\else
  \ifdefined\StandaloneSupplement\else
    \clearpage
    \onecolumngrid
    \begin{center}
      \large\bfseries Supporting Information for\\
      \papertitle
    \end{center}
    \twocolumngrid
  \fi
  \supplementnumbering
  \glsresetall
  \begin{bibunit}

\input{supplement-body}
    \paperbibliography
  \end{bibunit}
\fi
\end{document}

%% file: manuscript-unicode.tex
\DeclareUnicodeCharacter{0394}{\ensuremath{\Delta}}
\DeclareUnicodeCharacter{03A6}{\ensuremath{\Phi}}
\DeclareUnicodeCharacter{03A9}{\ensuremath{\Omega}}
\DeclareUnicodeCharacter{03BC}{\ensuremath{\mu}}
\DeclareUnicodeCharacter{03C0}{\ensuremath{\pi}}
\DeclareUnicodeCharacter{03B7}{\ensuremath{\eta}}
\DeclareUnicodeCharacter{03C4}{\ensuremath{\tau}}
\DeclareUnicodeCharacter{03B4}{\ensuremath{\delta}}
\DeclareUnicodeCharacter{03B3}{\ensuremath{\gamma}}
\DeclareUnicodeCharacter{039B}{\ensuremath{\Lambda}}
\DeclareUnicodeCharacter{03B1}{\ensuremath{\alpha}}
\DeclareUnicodeCharacter{2248}{\ensuremath{\approx}}
\DeclareUnicodeCharacter{2212}{\ensuremath{-}}
\DeclareUnicodeCharacter{221E}{\ensuremath{\infty}}
\DeclareUnicodeCharacter{2192}{\ensuremath{\to}}
\DeclareUnicodeCharacter{22A5}{\ensuremath{\perp}}
\DeclareUnicodeCharacter{2126}{\ensuremath{\Omega}}
\DeclareUnicodeCharacter{2103}{\textdegree C}
\DeclareUnicodeCharacter{2077}{\textsuperscript{7}}
\DeclareUnicodeCharacter{207B}{\textsuperscript{\ensuremath{-}}}
\DeclareUnicodeCharacter{2081}{\textsubscript{1}}
\DeclareUnicodeCharacter{2082}{\textsubscript{2}}
\DeclareUnicodeCharacter{27E8}{\ensuremath{\langle}}
\DeclareUnicodeCharacter{27E9}{\ensuremath{\rangle}}
\DeclareUnicodeCharacter{3016}{[}
\DeclareUnicodeCharacter{3017}{]}
\DeclareUnicodeCharacter{2011}{\mbox{-}}

%% file: frontmatter.tex
\newacronym{awg}{AWG}{American Wire Gauge}
\newacronym{dnp}{DNP}{Dynamic Nuclear Polarization}
\newacronym{edt}{EDT}{Electronics Desktop}
\newacronym{endor}{ENDOR}{Electron--Nuclear Double Resonance}
\newacronym{esr}{ESR}{Electron Spin Resonance}
\newacronym{fem}{FEM}{Finite Element Method}
\newacronym{fwhm}{FWHM}{Full Width at Half Maximum}
\newacronym{hfss}{HFSS}{High Frequency Structure Simulator}
\newacronym{mri}{MRI}{Magnetic Resonance Imaging}
\newacronym{mw}{μw}{Microwave}
\newacronym{nmr}{NMR}{Nuclear Magnetic Resonance}
\newacronym{odnp}{ODNP}{Overhauser Dynamic Nuclear Polarization}
\newacronym{pchip}{PCHIP}{Piecewise Cubic Hermite Interpolating
Polynomial}
\newacronym{pec}{PEC}{Perfect Electric Conductor}
\newacronym{pml}{PML}{Perfectly Matched Layer}
\newacronym{rf}{rf}{Radio Frequency}
\newacronym{rlc}{RLC}{Resistor--Inductor--Capacitor}
\newacronym{rt}{RT}{Room Temperature}
\newacronym{ssnmr}{SSNMR}{Solid-State Nuclear Magnetic Resonance}
\newacronym{te}{TE}{Transverse Electric}
\newacronym{tm}{TM}{Transverse Magnetic}
\newacronym{yaml}{YAML}{YAML Ain't Markup Language}
\newcommand{\papertitle}{A Reciprocal Approach to Coupling Design:
Tuning the Brightness of Modes and the Influence of Silent Modes}
\hypersetup{pdftitle={A Reciprocal Approach to Coupling Design: Tuning the Brightness of Modes and the Influence of Silent Modes},pdfauthor={Warren Kincaid; Alec Beaton; Eldon Hard; John M Franck}}
\newcommand{\paperauthors}{%
  \author{Warren Kincaid}%
  \author{Alec Beaton}%
  \author{Eldon Hard}%
  \author{John M Franck}%
}
\newcommand{\paperabstract}{%
  \begin{abstract}
  This paper outlines a unique and comprehensive strategy for novel
  microwave resonator design. This strategy is required because, when
  performing certain types of spectroscopy, it becomes necessary to
  excite molecules at two very different frequencies. For example, when
  transferring polarization from electron spins onto nuclear spins, as
  in Overhauser Dynamic Nuclear Polarization, one must design a
  microwave resonator that focuses the microwave magnetic field,
  \(B_1\), on the sample, while also integrating a lumped circuit
  element into the cavity to focus a much lower frequency
  (\glsunset{rf}\acrshort{rf}) magnetic field on the sample. In the
  specific example here, inserting a metal coil into a microwave
  resonator risks dramatically disturbing the desired field patterns of
  the mode. Eigenmode simulations offer a distinct advantage over
  waveport simulations in that they can reveal the underlying
  mathematical structure of the resonator design and provide intuitive
  guidance about how to optimize design parameters. However, they pose
  challenges in terms of understanding how this design can be coupled to
  a waveguide or other transmission line, in terms of quantifying how
  well the coupled power gives rise to desired fields at the sample.
  Python scripting drives the parametric variations of the eigenmode
  simulation, while \gls{pml} boundaries model coupling to the
  transmission line, and a simple mathematical analysis predicts the
  resonator efficiency (\(\Lambda\)). These tools overcome these
  challenges and demonstrate the resulting strategy with the simulation
  of an X-band microwave resonator that successfully integrates a
  solenoidal \gls{nmr} coil without degrading the performance of the
  microwave resonator. This design strategy will open up opportunities
  for creative new resonator designs for \gls{endor}, \gls{dnp} in
  \gls{ssnmr}, high frequency \gls{mri} applications, as well as many
  other areas that employ microwave resonators.
  \end{abstract}
}

%% file: main.bbl
\ifcase\arxivbibunit\relax
\or
\begin{thebibliography}{10}
\newcommand{\enquote}[1]{``#1''}
\expandafter\ifx\csname urlstyle\endcsname\relax
  \providecommand{\doi}[1]{doi:\discretionary{}{}{}#1}\else
  \providecommand{\doi}{doi:\discretionary{}{}{}\begingroup
  \urlstyle{rm}\Url}\fi

\bibitem{Poole1996EleSpiRes}
C.~P. Poole.
\newblock \emph{Electron Spin Resonance: A Comprehensive Treatise on
  Experimental Techniques}.
\newblock Dover Publications, Mineola, N.Y (1996).
\newblock ISBN 978-0-486-69444-3.

\bibitem{Prisner2016LiqDNP}
T.~Prisner, V.~Denysenkov, and D.~Sezer.
\newblock \enquote{Liquid state {{DNP}} at high magnetic fields:
  {{Instrumentation}}, experimental results and atomistic modelling by
  molecular dynamics simulations.}
\newblock \emph{Journal of Magnetic Resonance}, 264:68--77 (2016).
  \doi{10.1016/j.jmr.2015.11.004}.

\bibitem{Maly2025}
T.~Maly and T.~J. Keller.
\newblock \enquote{Instrumentation for high-field dynamic nuclear polarization
  and electron paramagnetic resonance spectroscopy.}
\newblock \emph{The European Physical Journal A}, 61(1):18 (2025).
  \doi{10.1140/epja/s10050-025-01483-y}.

\bibitem{franckOverhauserDynamicNuclear2019}
J.~M. Franck and S.~Han.
\newblock \emph{Overhauser {{Dynamic Nuclear Polarization}} for the {{Study}}
  of {{Hydration Dynamics}}, {{Explained}}}, volume 615, pages 131--175.
\newblock Elsevier (2019).
\newblock ISBN 978-0-12-816762-5.

\bibitem{Han2015RFChaMag}
K.~Han, M.~Swaminathan, R.~Pulugurtha, H.~Sharma, R.~Tummala, B.~M. Rawlings,
  and V.~Nair.
\newblock \enquote{{{RF}} characterization of magnetodielectric material using
  cavity perturbation technique.}
\newblock \emph{IEEE Transactions on Components, Packaging and Manufacturing
  Technology}, 5(12):1850--1859 (2015). \doi{10.1109/TCPMT.2015.2465383}.

\bibitem{Lin2006CavMeaCom}
M.~Lin, M.~H. Duane, and M.~N. Afsar.
\newblock \enquote{Cavity-perturbation measurement of complex permittivity and
  permeability of common ferrimagnetics in microwave-frequency range.}
\newblock \emph{IEEE transactions on magnetics}, 42(10):2885--2887 (2006).
  \doi{10.1109/TMAG.2006.879885}.

\bibitem{Sklyuyev2006MeaComPer}
A.~Sklyuyev, M.~Ciureanu, C.~Akyel, P.~Ciureanu, D.~Menard, and A.~Yelon.
\newblock \enquote{Measurement of complex permeability of ferromagnetic
  nanowires using cavity perturbation techniques.}
\newblock pages 1486--1489. IEEE (2006).

\bibitem{Meidlinger2009GenPerThe}
D.~Meidlinger.
\newblock \enquote{A general perturbation theory for cavity mode field
  patterns.}
\newblock \emph{Proceedings of SRF2009, Berlin, Germany, THPPO005} (2009).

\bibitem{Gorgizadeh2018}
S.~Gorgizadeh, T.~Flisgen, and U.~{van Rienen}.
\newblock \enquote{Eigenmode computation of cavities with perturbed geometry
  using matrix perturbation methods applied on generalized eigenvalue
  problems.}
\newblock \emph{Journal of Computational Physics}, 364:347--364 (2018).
  \doi{10.1016/j.jcp.2018.03.012}.

\bibitem{Dombrowski1984}
G.~E. Dombrowski.
\newblock \enquote{Matrix formulation of {{Slater}}'s cavity perturbation
  theorem.}
\newblock \emph{Journal of Applied Physics}, 55(7):2648--2650 (1984).
  \doi{10.1063/1.333274}.

\bibitem{Hyde2019UniFieRes}
J.~S. Hyde, J.~W. Sidabras, and R.~R. Mett.
\newblock \enquote{Uniform {{Field Resonators}} for {{EPR Spectroscopy}}: {{A
  Review}}.}
\newblock \emph{Cell Biochemistry and Biophysics}, 77(1):3--14 (2019).
  \doi{10.1007/s12013-018-0845-6}.

\bibitem{Rinard1994RelBenOve}
G.~Rinard, R.~Quine, S.~Eaton, G.~Eaton, and W.~Froncisz.
\newblock \enquote{Relative {{Benefits}} of {{Overcoupled Resonators}} vs
  {{Inherently Low-Q Resonators}} for {{Pulsed Magnetic Resonance}}.}
\newblock \emph{Journal of Magnetic Resonance, Series A}, 108(1):71--81 (1994).
  \doi{10.1006/jmra.1994.1090}.

\bibitem{Bennati1999}
M.~Bennati, C.~Farrar, J.~Bryant, S.~Inati, V.~Weis, G.~Gerfen,
  P.~{Riggs-Gelasco}, J.~Stubbe, and R.~Griffin.
\newblock \enquote{Pulsed {{Electron-Nuclear Double Resonance}} ({{ENDOR}}) at
  140 {{GHz}}.}
\newblock \emph{Journal of Magnetic Resonance}, 138(2):232--243 (1999).
  \doi{10.1006/jmre.1999.1727}.

\bibitem{Neudert2014AldGraRes}
O.~Neudert, H.-P. Raich, C.~Mattea, S.~Stapf, and K.~M{\"u}nnemann.
\newblock \enquote{An {{Alderman}}--{{Grant}} resonator for {{S-Band Dynamic
  Nuclear Polarization}}.}
\newblock \emph{Journal of Magnetic Resonance}, 242:79--85 (2014).
  \doi{10.1016/j.jmr.2014.02.001}.

\bibitem{He2021}
Y.~He, R.~Kang, Z.~Shi, X.~Rong, and J.~Du.
\newblock \enquote{A {{New Design}} of {{Resonant Cavity}} for the {{W}}-band
  {{EPR}} spectrometer.} (2021).

\bibitem{Dorio1979}
M.~M. Dorio and J.~H. Freed, editors.
\newblock \emph{Multiple {{Electron Resonance Spectroscopy}}}.
\newblock Springer US, Boston, MA (1979).
\newblock ISBN 978-1-4684-3443-9 978-1-4684-3441-5.

\bibitem{Mett2008DieMicRes}
R.~R. Mett, J.~W. Sidabras, I.~S. Golovina, and J.~S. Hyde.
\newblock \enquote{Dielectric microwave resonators in
  \textbraceleft{{TE011}}\textbraceright{} cavities for electron paramagnetic
  resonance spectroscopy.}
\newblock \emph{Review of Scientific Instruments}, 79(9):094702 (2008). PMID:
  19044441. \doi{10.1063/1.2976033}.

\bibitem{Doll2012LiqStaDNP}
A.~Doll, E.~Bordignon, B.~Joseph, R.~Tschaggelar, and G.~Jeschke.
\newblock \enquote{Liquid state {{DNP}} for water accessibility measurements on
  spin-labeled membrane proteins at physiological temperatures.}
\newblock \emph{Journal of Magnetic Resonance}, 222:34--43 (2012).
  \doi{10.1016/j.jmr.2012.06.003}.

\bibitem{Poole1996EleSpiResCh4Iris}
\emph{{{Chapter4Iris}}}, pages 113--114.
\newblock Dover Publications, Mineola, N.Y (1996).
\newblock ISBN 978-0-486-69444-3.

\bibitem{Hyde2022DisEPRCon}
J.~S. Hyde, R.~A. Strangeway, and J.~W. Sidabras.
\newblock \enquote{Dispersion {{EPR}}: Considerations for low-frequency
  experiments.}
\newblock \emph{Applied Magnetic Resonance}, 53(1):193--206 (2022).
  \doi{10.1007/s00723-021-01352-z}.

\bibitem{HenkeBasConIi}
H.~Henke.
\newblock \enquote{Basic concepts i and ii.}
\newblock page~32.

\bibitem{Keiter1983SpeSilFun}
R.~L. Keiter.
\newblock \enquote{Spectroscopically silent fundamental vibrations.}
\newblock \emph{Journal of Chemical Education}, 60(8):625 (1983).
  \doi{10.1021/ed060p625}.

\bibitem{Martin1994ObsAssSil}
M.~C. Martin, X.~Du, J.~Kwon, and L.~Mihaly.
\newblock \enquote{Observation and assignment of silent and higher-order
  vibrations in the infrared transmission of {{C}}$_{60}$ crystals.}
\newblock \emph{Physical Review B}, 50(1):173--183 (1994).
  \doi{10.1103/PhysRevB.50.173}.

\bibitem{Zhang2008PlaIndTra}
S.~Zhang, D.~A. Genov, Y.~Wang, M.~Liu, and X.~Zhang.
\newblock \enquote{Plasmon-induced transparency in metamaterials.}
\newblock \emph{Physical Review Letters}, 101(4):047401 (2008).
  \doi{10.1103/PhysRevLett.101.047401}.

\bibitem{Harrington1961GeneralizedCurrent}
R.~F. Harrington.
\newblock \emph{Time-Harmonic Electromagnetic Fields}, chapter~1, pages 7--8.
\newblock McGraw-Hill, New York (1961).
\newblock Sec. 1-4, The Generalized Current Concept; Eqs. (1-17), (1-20),
  (1-24).

\bibitem{Froncisz1982}
W.~Froncisz and J.~S. Hyde.
\newblock \enquote{The loop-gap resonator: A new microwave lumped circuit
  {{ESR}} sample structure.}
\newblock \emph{Journal of Magnetic Resonance (1969)}, 47(3):515--521 (1982).
  \doi{10.1016/0022-2364(82)90221-9}.

\bibitem{Pozar2012ResonantCircuits}
D.~M. Pozar.
\newblock \emph{Microwave Engineering}, chapter~6, pages 272--278.
\newblock Wiley, Hoboken, NJ, 4 edition (2012).
\newblock ISBN 978-0-470-63155-3.
\newblock Sec. 6.1, Series and Parallel Resonant Circuits: resonance occurs
  when the average stored magnetic and electric energies are equal.

\bibitem{Pozar2012CavityPerturbation}
D.~M. Pozar.
\newblock \emph{Microwave Engineering}, chapter~6, pages 306--311.
\newblock Wiley, Hoboken, NJ, 4 edition (2012).
\newblock ISBN 978-0-470-63155-3.
\newblock Sec. 6.7, Cavity Perturbations; Eq. (6.100), p. 308: material
  perturbation frequency shift; Eqs. (6.105)--(6.108), p. 310: shape
  perturbation, fractional frequency shift as (dWm - dWe)/(Wm + We); Example
  6.8, pp. 311--312: tuning screw in a TE101 cavity.

\bibitem{Brackebusch2011CalHigFre}
K.~Brackebusch, H.~W. Glock, and U.~{van Rienen}.
\newblock \enquote{Calculation of high frequency fields in resonant cavities
  based on perturbation theory.}
\newblock In \enquote{Proceedings of 2nd {{International Particle Accelerator
  Conference}}, {{San Sebastian}}, {{Spain}}, {{September}},} pages 4--9
  (2011).

\bibitem{Brackebusch2012ImpAspEig}
K.~Brackebusch, U.~{van Rienen}, and R.~Warnem{\"u}nde.
\newblock \enquote{Implementational {{Aspects}} of {{Eigenmode Computation}}
  based on {{Perturbation Theory}}.}
\newblock In \enquote{Proceedings of 11th {{ICAP}}, {{Warnemuende}},
  {{Germany}}, {{August}},} pages 19--24 (2012).

\bibitem{Kaminker2015}
I.~Kaminker, R.~Barnes, and S.~Han.
\newblock \enquote{Overhauser {{Dynamic Nuclear Polarization Studies}} on
  {{Local Water Dynamics}}.}
\newblock In P.~Z. Qin and K.~Warncke, editors, \enquote{Methods in
  {{Enzymology}},} volume 564, pages 457--483. Academic Press (2015).
\newblock ISBN 978-0-12-802835-3.

\bibitem{Franck2013QuaCwOve}
J.~M. Franck, A.~Pavlova, J.~A. Scott, and S.~Han.
\newblock \enquote{Quantitative cw {{Overhauser}} effect dynamic nuclear
  polarization for the analysis of local water dynamics.}
\newblock \emph{Progress in Nuclear Magnetic Resonance Spectroscopy}, 74:33--56
  (2013). PMID: 24083461. \doi{10.1016/j.pnmrs.2013.06.001}.

\bibitem{Guinness2025SepDetCha}
A.~Guinness, A.~A. Beaton, and J.~M. Franck.
\newblock \enquote{Separate and detailed characterization of signal and noise
  at low resonance frequencies.}
\newblock \emph{Journal of Magnetic Resonance}, 381:107956 (2025).
  \doi{10.1016/j.jmr.2025.107956}.

\bibitem{Doty2007}
F.~D. Doty.
\newblock \enquote{Probe {{Design}} and {{Construction}}.}
\newblock In R.~K. Harris and R.~L. Wasylishen, editors, \enquote{{{eMagRes}},}
  page emrstm0414.pub2. John Wiley \& Sons, Ltd, Chichester, UK (2007).
\newblock ISBN 978-0-470-03459-0.

\bibitem{Hoult1976SigRatNuc}
D.~Hoult and R.~Richards.
\newblock \enquote{The signal-to-noise ratio of the nuclear magnetic resonance
  experiment.}
\newblock \emph{Journal of Magnetic Resonance (1969)}, 24(1):71--85 (1976).
  PMID: 22152352. \doi{10.1016/0022-2364(76)90233-X}.

\bibitem{Ortner2020Magpylib}
M.~Ortner and L.~G. Coliado~Bandeira.
\newblock \enquote{Magpylib: A free python package for magnetic field
  computation.}
\newblock \emph{SoftwareX}, 11:100466 (2020).
  \doi{10.1016/j.softx.2020.100466}.

\bibitem{Barr2022SloWavLon}
L.~E. Barr, G.~P. Ward, A.~P. Hibbins, E.~Hendry, and J.~R. Sambles.
\newblock \enquote{Slow waves on long helices.}
\newblock \emph{Scientific Reports}, 12(1):1902 (2022).
  \doi{10.1038/s41598-022-05345-1}.

\bibitem{Dorio2012MulEleRes}
M.~M. Dorio.
\newblock \emph{Multiple {{Electron Resonance Spectroscopy}}}.
\newblock Springer Science \& Business Media (2012).
\newblock ISBN 978-1-4684-3441-5.

\bibitem{Pearlman1967}
M.~R. Pearlman and R.~H. Webb.
\newblock \enquote{Characteristics of {{Traveling Wave Helices}} in {{ESR
  Spectrometers}}.}
\newblock \emph{Review of Scientific Instruments}, 38(9):1264--1267 (1967).
  \doi{10.1063/1.1721078}.

\bibitem{S.Taleb1990VerXbaEle}
{S. Taleb}, S.~Taleb, {T.W. Hijmans}, T.~W. Hijmans, {W. G. Clark}, and W.~G.
  Clark.
\newblock \enquote{Very-low-temperature {{X}}-band electron-spin-resonance
  spectroscopy with small slow-wave resonant structures.}
\newblock \emph{Review of Scientific Instruments}, 61(9):2354--2359 (1990).
  \doi{10.1063/1.1141363}.

\bibitem{SchmalbeinEndSpeUsi1972}
D.~Schmalbein, A.~Witte, R.~R{\"o}der, and G.~Laukien.
\newblock \enquote{An endor spectrometer using a slow wave resonance system.}
\newblock \emph{Review of Scientific Instruments}, 43(11):1664--1667 (1972).
  \doi{10.1063/1.1685519}.

\bibitem{SidabrasExtElePar2019}
J.~W. Sidabras, J.~Duan, M.~Winkler, T.~Happe, R.~Hussein, A.~Zouni, D.~Suter,
  A.~Schnegg, W.~Lubitz, and E.~J. Reijerse.
\newblock \enquote{Extending electron paramagnetic resonance to nanoliter
  volume protein single crystals using a self-resonant microhelix.}
\newblock \emph{Science Advances}, 5(10):eaay1394 (2019).
  \doi{10.1126/sciadv.aay1394}.

\bibitem{Volino1968}
F.~Volino, F.~Csakvary, and P.~Servoz-Gavin.
\newblock \enquote{Resonant {{Helices}} and {{Their Application}} to {{Magnetic
  Resonance}}.}
\newblock \emph{Review of Scientific Instruments}, 39(11):1660--1665 (1968).
  \doi{10.1063/1.1683198}.

\bibitem{Webb1962}
R.~H. Webb.
\newblock \enquote{Use of {{Traveling Wave Helices}} in {{ESR}} and {{Double
  Resonance Spectrometers}}.}
\newblock \emph{Review of Scientific Instruments}, 33(7):732--737 (1962).
  \doi{10.1063/1.1717946}.

\bibitem{Pham2025SpeTheNon}
D.~N. Pham, R.~D. Li, and H.~E. T{\"u}reci.
\newblock \enquote{Spectral theory for nonlinear superconducting microwave
  systems: Extracting relaxation rates and mode hybridization.}
\newblock \emph{Physical Review Applied}, 23(6):064009 (2025).
  \doi{10.1103/slwj-33nx}.

\bibitem{Rapidis2019ChaHAYAxi}
N.~M. Rapidis, S.~M. Lewis, and K.~A. Van~Bibber.
\newblock \enquote{Characterization of the {{HAYSTAC}} axion dark matter search
  cavity using microwave measurement and simulation techniques.}
\newblock \emph{Review of Scientific Instruments}, 90(2):024706 (2019).
  \doi{10.1063/1.5055246}.

\bibitem{Stern2019AvoModCro}
I.~Stern, G.~Carosi, N.~Sullivan, and D.~Tanner.
\newblock \enquote{Avoided mode crossings in cylindrical microwave cavities.}
\newblock \emph{Physical Review Applied}, 12(4):044016 (2019).
  \doi{10.1103/PhysRevApplied.12.044016}.

\bibitem{folliNovelDualMode2020}
A.~Folli, H.~Choi, M.~Barter, J.~Harari, E.~Richards, D.~Slocombe, A.~Porch,
  and D.~M. Murphy.
\newblock \enquote{A novel dual mode {{X}}-band {{EPR}} resonator for rapid in
  situ microwave heating.}
\newblock \emph{Journal of Magnetic Resonance}, 310:106644 (2020).
  \doi{10.1016/j.jmr.2019.106644}.

\bibitem{Avdievich2001MulProEPR}
N.~I. Avdievich and G.~J. Gerfen.
\newblock \enquote{Multifrequency {{Probe}} for {{Pulsed EPR}} and {{ENDOR
  Spectroscopy}}.}
\newblock \emph{Journal of Magnetic Resonance}, 153(2):178--185 (2001).
  \doi{10.1006/jmre.2001.2450}.

\bibitem{Zweygart1994TM110ENDOR}
W.~Zweygart, R.~Thanner, and W.~Lubitz.
\newblock \enquote{An {{Improved TM110 ENDOR Cavity}} for the {{Investigation}}
  of {{Transition Metal Complexes}}.}
\newblock \emph{Journal of Magnetic Resonance, Series A}, 109(2):172--176
  (1994). \doi{10.1006/jmra.1994.1151}.

\bibitem{Borbat1997MulTwoFou}
P.~P. Borbat, R.~H. Crepeau, and J.~H. Freed.
\newblock \enquote{Multifrequency {{Two-Dimensional Fourier Transform ESR}}:
  {{An X}}/{{Ku-Band Spectrometer}}.}
\newblock \emph{J. Magn. Reson.}, 127(2):155--167 (1997). PMID: 9281479.
  \doi{10.1006/jmre.1997.1201}.

\bibitem{BarShalom2001EstAppTra}
Y.~Bar-Shalom, X.~R. Li, and T.~Kirubarajan.
\newblock \emph{Estimation with Applications to Tracking and Navigation:
  Theory, Algorithms and Software}.
\newblock Wiley, New York (2001).
\newblock ISBN 978-0-471-41655-5.

\bibitem{Kalman1960NewAppLin}
R.~E. Kalman.
\newblock \enquote{A new approach to linear filtering and prediction problems.}
\newblock \emph{Journal of Basic Engineering}, 82(1):35--45 (1960).
  \doi{10.1115/1.3662552}.

\bibitem{Kuhn1955HunMetAss}
H.~W. Kuhn.
\newblock \enquote{The {{Hungarian}} method for the assignment problem.}
\newblock \emph{Naval Research Logistics Quarterly}, 2(1--2):83--97 (1955).
  \doi{10.1002/nav.3800020109}.

\bibitem{Pozar2012GuideWavelength}
D.~M. Pozar.
\newblock \emph{Microwave Engineering}, chapter~3, page 113.
\newblock Wiley, Hoboken, NJ, 4 edition (2012).
\newblock ISBN 978-0-470-63155-3.
\newblock Sec. 3.3, Rectangular Waveguide; Eq. (3.85), TE10 cutoff frequency
  for a > b; Eq. (3.87), guide wavelength.

\end{thebibliography}
\or
\begin{thebibliography}{1}
\newcommand{\enquote}[1]{``#1''}
\expandafter\ifx\csname urlstyle\endcsname\relax
  \providecommand{\doi}[1]{doi:\discretionary{}{}{}#1}\else
  \providecommand{\doi}{doi:\discretionary{}{}{}\begingroup
  \urlstyle{rm}\Url}\fi

\bibitem{Pozar2012MicEng}
D.~M. Pozar.
\newblock \emph{Microwave Engineering}.
\newblock Wiley, Hoboken, NJ, 4th ed edition (2012).
\newblock ISBN 978-0-470-63155-3.

\bibitem{Pozar2012ConductorFields}
D.~M. Pozar.
\newblock \emph{Microwave Engineering}, chapter~1, pages 28--31.
\newblock Wiley, Hoboken, NJ, 4 edition (2012).
\newblock ISBN 978-0-470-63155-3.
\newblock Eq. (1.96), p. 28: relation between E and H in conducting media; Eqs.
  (1.113)--(1.114), p. 31: complex propagation constant and good-conductor
  intrinsic impedance, including the 45-degree phase shift.

\end{thebibliography}
\fi

%% file: manuscript-body.tex
\section{Introduction:}\label{introduction}

Traditional design strategies jump from eigenmode simulations of closed
resonators to waveport simulations of well-coupled designs. However, by
modeling a dissipative element attached to a section of transmission
line, an eigenmode simulation can accurately model the operation of a
coupling device, and even predict the geometry that leads to critical
(impedance-matched) coupling with the transmission line. In particular,
here, a \gls{pml} embedded at the open end of a waveguide models the
radiative losses from the resonator into the waveguide, and standard
theory can then quantify the exact coupling constant. This paper has two
overall foci: (1) maximizing the benefits of traditional eigenmode
simulations and (2) providing a transitional bridge between eigenmode
simulations of closed designs and waveport simulations of well-coupled
designs. In particular, in the example reported here, the developing
liquid-state \gls{odnp} spectroscopy technique requires a device that
functions as both an \gls{esr} resonator and
\ifglsused{nmr}{an}{a} \gls{nmr} probe.

The \gls{odnp} resonator thus represents a specific example of a more
general design case that incorporates two or more conflicting sets of
requirements. The design criteria for a high-sensitivity \gls{esr}
\gls{mw} resonator \emph{vs.} for an incorporation of a high-sensitivity
\gls{nmr} \gls{rf} resonator (the \gls{nmr} probe) conflict. \gls{esr}
resonators focus the \gls{mw} (9~GHz) magnetic field on the sample in
order to efficiently generate and to efficiently read out an electron
spin transition \citep{Poole1996EleSpiRes}. \gls{odnp} transfers the
spin orientation from this transition onto the nuclear spins of water
and then reads out the resulting magnetic field from the nuclear spins
in a \gls{nmr} experiment with a low-frequency \gls{rf} (15~MHz)
resonant circuit
\citep{Prisner2016LiqDNP, Maly2025, franckOverhauserDynamicNuclear2019}.
The inductor of this \gls{rf} circuit (the \gls{nmr} probe) must
surround the sample and has the potential to dramatically disrupt the
\gls{mw} fields\citep{Han2015RFChaMag}. For this reason, many designs
rely on a saddle or hairpin loop coil that avoids placing wires parallel
to the \gls{mw} electric fields -- sacrificing \gls{nmr} sensitivity to
achieve \gls{esr} compatibility. However, a solenoid more easily
disrupts the resonant \gls{mw} field essential to \gls{esr}.
Furthermore, \gls{esr} and \gls{nmr} both place restrictions on the
orientation of the \gls{mw} and \gls{rf} (respectively) magnetic fields
that can in turn place geometric constraints on the device that couples
the resonator to the waveguide.

The three main obstacles overcome here are expected to recur for almost
all resonator design problems. First, the literature already makes it
clear how comprehensive eigenmode simulations can offer insight into
perturbations of the desired resonator mode
\citep{Lin2006CavMeaCom, Sklyuyev2006MeaComPer, Meidlinger2009GenPerThe, Gorgizadeh2018, Dombrowski1984},
but a systematic method for analyzing how the eigenmode map (and
therefore the perturbations) vary as a function of design parameters
must be developed. Second, clear algebra must explain the relationship
between the resonator efficiency factor (\(\Lambda\) in units of
\(\text{T}/\sqrt{\text{W}}\)) \emph{vs.} the fields and \(Q\) factor
reported by the eigenmode simulation
\citep{Hyde2019UniFieRes, Rinard1994RelBenOve}. Third and finally, while
waveport simulations can simulate coupling to the transmission line, a
method for investigating and optimizing very sub-optimal coupling
devices must be developed.

As a specific example here of this first obstacle, inspired by uses of
solenoid \gls{nmr} coils in similar \gls{dnp} applications
\citep{Bennati1999, Neudert2014AldGraRes, He2021, Dorio1979}, a solenoid
\gls{nmr} coil can be integrated within a rectangular \gls{esr} cavity.
For some modes, this inclusion can be viewed as a perturbation. However,
the solenoid also introduces new, undesired resonant modes that
hybridize with the desired resonant mode of the cavity, sometimes with
extremely drastic and detrimental effects (see sec.~\ref{sec:avoidHybr},
fig.~\ref{fig:BadPitch0p8mmCoupled}). Simulations that track how
variations in design parameters affect the resonance frequency,
\(Q\)-factor, and fields of the eigenmodes offer the information needed
to avoid such hybridization. However, while popular simulation software
(\emph{e.g.} Ansys Electronics Desktop, née \gls{hfss}) offers automated
methods for tracking the response of a waveport simulation to variations
of design parameters, these techniques do not extend to eigenmode
simulations that track multiple eigenmodes. Sec.~\ref{sec:avoidHybr}
(see fig.~\ref{fig:MappingModesByFreqvPitchUncoupled} and
fig.~\ref{fig:MappingModesByFreqvPitchCoupled} for uncoupled and coupled
examples, respectively) overcomes this obstacle by leveraging the
scripting capabilities of \gls{hfss} and implementing some basic
post-processing scripts to interpolate mode properties between discrete
steps of design (\emph{i.e.} geometry) parameters.

The second challenge during resonator design is extracting a reliable
value of the fields at the sample's location for a given input power. In
the eigenmode setup, we can get a sense of a resonator's quality factor
(Q) and some overall field strength values directly from the ANSYS
eigenmode solution setup. In particular, to assess the resonator's
performance, simulated quantities like \(Q\) and the field strength must
be converting into a resonator efficiency parameter (\(\Lambda\)).
Within an eigenmode solution setup, existing protocols require closed
structures and avoid the crucial design problem of coupling the
resonator to a transmission line that supplies power -- \emph{i.e.} a
coaxial cable or (here) a waveguide\citep{Mett2008DieMicRes}. This
results in a bottleneck in the design process when eigenmode simulations
are converted to waveport simulations (where the waveport represents the
transmission line); this step requires not only a change of simulation
type, but the simultaneous addition of physical design elements (the
``coupling device'') that efficiently couple to the
waveport\citep{Neudert2014AldGraRes}. By having a method for
approximating \(\Lambda\) within the eigenmode setup we can take
advantage of the ability to model a coupled design and maximize the
benefits of traditional eigenmode solutions (see
Sec.~\ref{sec:couplingPower}).

This third obstacle (developing a coupling design from scratch) requires
further discussion. Cavity resonators require some method of supplying
power to the device, referred to as a ``coupling device'': \emph{e.g.},
a coupling iris controlling the entry/exit of power to a resonator
through a waveguide, or a coupling loop that controls entry/exit of
power through a coaxial line \citep{Poole1996EleSpiRes}. While driven
waveport simulations model coupling, the first choice of coupling device
design might either dramatically undercouple or dramatically overcouple
to the transmission line. Poorly coupled designs of either type can
yield a null result (little to no transmission of power into the
resonator) in a waveport simulation \citep{Rinard1994RelBenOve}. Of
greater import, a waveport simulation cannot detect nearby ``silent''
modes (modes that accept almost no power from the transmission line: see
sec.~\ref{sec:Qcoupling}); however, as will be shown in
sec.~\ref{sec:avoidHybr}, fig.~\ref{fig:MappingModesByFreqvPitchCoupled}
their lack of coupling does \emph{not} mean that they do not affect the
resonator performance and resilience. Finally, both issues are
complicated by the fact that the coupling device affects the resonance
frequency to an unknown extent. Thus, even in simulations, resonator
designs frequently rely on well-tested coupling devices that are already
known to couple well to a particular mode
\citep{Doll2012LiqStaDNP, Mett2008DieMicRes}. Unless they are required
by unusual geometric constraints, unconventional coupling devices are
often disregarded for more traditional designs in the adaptation of a
resonator design for realistic use.

This paper overcomes the third obstacle with a simulation protocol that
bridges between closed eigenmode simulations and driven modal waveport
simulations. Specifically, adding a matched dissipative element to a
section of transmission line allows an eigenmode simulation to
accurately model the operation of a coupling device. Standard theory can
then quantify the exact coupling constant, even at extreme values of
over- or under-coupling \citep{Rinard1994RelBenOve}. In particular, this
strategy can rapidly explore different classes of coupling designs
\citep{Poole1996EleSpiResCh4Iris}, visualize the evanescent fields
involved (sec.~\ref{sec:couplingBeta}), optimize one to critical
coupling \citep{Rinard1994RelBenOve}, and finally guide the addition of
design elements to enable tunability of the impedance matching
(sec.~\ref{sec:couplingBeta}). Once optimized, the critical coupling can
also be validated by a standard waveport simulation.

\section{Theory}\label{theory}

\subsection{\texorpdfstring{Relationship Between \(Q\) Factor and
Coupling}{Relationship Between Q Factor and Coupling}}\label{sec:Qcoupling}

An eigenmode simulation predicts the resonator's quality factor (\(Q\)):
\begin{equation}\protect\phantomsection\label{eq:Qdef}{Q = \frac{2 \pi \nu_{0} E_{stored}}{P_{loss}}}\end{equation}
where \(\nu_{0}\) is the resonance frequency and \(E_{stored}\) is the
energy stored inside the \gls{mw} resonator. \(P_{loss}\) is the power
dissipated by the resonator (through resistances or dielectric loss),
and is proportional to \(E_{stored}\). Because \(P_{loss}/2\pi \nu_0\)
can be thought of as the energy dissipated per radian, \(Q\) is a
unitless quantity \citep{Poole1996EleSpiRes}. Furthermore, \(Q\) can be
related to the complex frequency as:
\begin{equation}\protect\phantomsection\label{eq:Qfreqrelat}{Q = \frac{\text{Re}[\tilde{\nu}]}{2\;\text{Im}[\tilde{\nu}]}
= \frac{\nu_0}{\Delta\nu}}\end{equation} where the eigenmode solver
returns the complex eigenfrequency \(\nu = \nu_{0} + i\Delta\nu/2\),
\(\nu_0\) is the real portion of the resonance frequency, and
\(\Delta\nu\) is the full width at half maximum of the resonance.

When a resonator with an initial \(Q\)-factor of \(Q_u\) (for
``uncoupled'') connects via a coupling device to a transmission line,
the resonator electromagnetically ``opens'' to the waveguide. An
energized resonator will leak (``radiate'') energy into the waveguide.
This leaking/radiation lowers coupling factor to \(Q_c\) (for
``coupled'' -- also sometimes called ``loaded''):
\begin{equation}\protect\phantomsection\label{eq:Qbreakdown}{\frac{1}{Q_{c}} = \frac{1}{Q_{u}} + \frac{1}{Q_{r}}
.}\end{equation} where \(1/Q_{r}\) is defined as the fraction of the
stored energy that moves from the resonator to the transmission line
every radian -- \emph{i.e.} every radian, the resonator radiates
\(E_{stored}/Q_r\) of energy into the transmission line
\citep{Poole1996EleSpiRes}.

Generally, the design of a coupling device aims to achieve a condition
of impedance match -- \emph{i.e.} critical coupling. This is the
condition where no power incident on the resonator reflects back up the
transmission line. It is equivalent to insuring that the power accepted
from the attached transmission line at resonance exactly balances the
power dissipated internally. Because the resonator is a passive device,
\(E_{stored}/Q_r\) is the energy radiated per radian during the
discharging of the resonator, but also the energy accepted into the
resonator per radian during charging (energizing) of the resonator.
Therefore, to achieve critical coupling (\emph{i.e.} impedance match),
\(1/Q_r\) must exactly match \(1/Q_u\): \emph{i.e.} \(Q_r=Q_u\),
\emph{i.e.} \(Q_c=Q_u/2\). More broadly, by comparing a cavity with and
without a coupling device,
\begin{equation}\protect\phantomsection\label{eq:BetaCoupling}{\beta = \frac{Q_u}{Q_r} = \frac{Q_{u}}{Q_{c}} - 1}\end{equation}
quantifies the degree of coupling between the resonator and its
transmission line.

(The middle equation shows that \(\beta\) gives the ratio of the
resonator's radiative and uncoupled \(Q\)-factors.) For the critically
coupled case, \(\beta=1\). As \(\beta\) strays from 1, the resonator
will then be more and more undercoupled (\(\beta<1\)) or overcoupled
(\(\beta>1\)).

The term `coupling' (\(\beta\)) here describes the ratio of power
transfer between the cavity and the transmission line to the power loss
within the cavity itself. It controls, but is not equal to, the fraction
of the incident power delivered to the resonator
\citep{Rinard1994RelBenOve},
\begin{equation}\protect\phantomsection\label{eq:PowerTransferBeta}{T_{\beta} =
\frac{2Q_{c}}{Q_{u}}
\left(2 - \frac{2Q_{c}}{Q_{u}}\right)
= \frac{4\beta}{(1+\beta)^{2}},}\end{equation} which reaches 100\% only
at \(\beta = 1\). (The remaining \(1-T_\beta\) fraction is reflected
from the coupling device.) Note also that at the resonance frequency,
\(\beta = Z_{in}/Z_0\), where \(Z_{in}\) is the input impedance of the
coupled resonator, and \(Z_0\) the characteristic impedance of the line
\citep{Hyde2022DisEPRCon, HenkeBasConIi}. For overcoupled modes, power
fails to enter the cavity from a transmission line for the same reason
that a load with a resistance higher than the characteristic impedance
of a transmission line reflects rather than accepts power from a
transmission line. At \(\beta \approx 38\), 90\% of the power is
rejected, and at higher \(\beta\), the fraction of power that makes it
into the resonator goes as \(T_\beta \approx 4/\beta\).

We employ the term ``silent modes'' to designate any mode where
\(|\beta-1|\gg 0\). This term makes an analogy to vibrational
spectroscopy, where it describes a mode that neither infrared nor Raman
spectroscopy can detect \citep{Keiter1983SpeSilFun}, but that still
hybridizes with, and so can be observed through, the active modes
\citep{Martin1994ObsAssSil}. A severely undercoupled mode
(\(\beta \ll 1\)) is equivalent to ``dark'' modes in optics
\citep{Zhang2008PlaIndTra}. A severely overcoupled mode
(\(\beta \gg 1\)), while not a dark mode, also reflects nearly all of
the incident power. (Though it does affect the phase of \(S_{1,1}\).)
Like silent modes in spectroscopy, sec.~\ref{sec:avoidHybr} shows that a
resonator silent mode can still alter the performance of a critically
coupled mode.

\subsection{Generalized Current Aids in Describing Coupling
Devices}\label{generalized-current-aids-in-describing-coupling-devices}

While waveport simulations necessarily include fields from waves
traveling from the waveport to the coupling device, as well as fields
reflected from the coupling device, eigenmode simulations directly
report on the evanescent field that couples the cavity to the
transmission line. This permits optimization of the evanescent fields
involved in coupling. In particular, the design demands an adjustable
coupling device that can achieve critical coupling even for samples with
different shapes and different dielectric losses -- all of which affect
\(Q_u\) and therefore demand that the coupling device provide a
different \(Q_r\) in order to achieve critical coupling.

The results will show that inclusion of the coupling device in an
eigenmode simulation provides an opportunity to directly investigate and
optimize the evanescent fields involved in coupling. While the concept
of generalized current proves generally useful, it proves particularly
useful for understanding and optimizing the evanescent fields present in
coupling devices.

We specifically employ the definition of the \emph{total generalized
electric current density} as the sum of displacement, conduction, and
impressed currents,\citep{Harrington1961GeneralizedCurrent}
\begin{equation}\protect\phantomsection\label{eq:totalCurrent}{\mathbf{J}^t =
\frac{\partial\mathbf{D}}{\partial t}
+\mathbf{J}^c+\mathbf{J}^i,}\end{equation} which successfully
abbreviates Ampere-Maxwell's Law as
\begin{equation}\protect\phantomsection\label{eq:ampereMaxwell}{\nabla\times\mathbf{H}
=\mathbf{J}^t.}\end{equation} Since most \gls{fem} simulations employ
harmonic fields, note that the time derivative becomes \(i\omega\),
which together with \(\mathbf{D}=\epsilon\mathbf{E}\) and
\(\mathbf{J}^c=\sigma\mathbf{E}\) (Ohm's law) yields
\begin{equation}\protect\phantomsection\label{eq:totalCurrentHarmonic}{\mathbf{J}^t =
(\sigma+i\omega\epsilon)\mathbf{E}
+\mathbf{J}^i
.}\end{equation} The generalized current flux \(\mathbf{J}^t\) forms
closed loops in space (it is divergenceless because it can be expressed
as a curl \emph{via} eq.~\ref{eq:ampereMaxwell}). It passes (as
displacement current) through dielectrics or free space across conductor
gaps -- not only traditional capacitors, but also structures like the
iris hole placed between a cavity resonator and a waveguide, or a peg
added to a waveguide for impedance adjustment, or even the extensive
free space inside a cavity resonator. It also passes (as conductive
current) through the walls of cavities, bridge structure in inductive
irises, or small loops designed as inductors (\emph{e.g.} in a loop-gap
resonator \citep{Froncisz1982}).

The process of resonator design can be rephrased as setting up one or
more self-supporting loops of generalized current. The harmonic form of
Maxwell-Faraday
\begin{equation}\protect\phantomsection\label{eq:maxwellFaraday}{\nabla \times \mathbf{E} = -i\omega \mathbf{B}}\end{equation}
can be understood in the abstract to state that every quarter-cycle, a
quarter-wavelength of microwave magnetic field flux converts into a
perpendicular loop of electric field. Together with
eq.~\ref{eq:ampereMaxwell}, which analogously states that generalized
current is similarly enclosed by a loop of magnetic field, this creates
the self-supporting conditions of resonance -- where the energy stored
in the magnetic field balances the energy stored in the electric field
\citep{Pozar2012ResonantCircuits}.

A resonator design offers one or more self-supporting loops of
generalized current, where metals conduct \(\mathbf{J}^t\) through small
regions of space (with minimal electric field), before releasing it to
jump between conductors (in the form of electric field through free
space or conductors). When passing \(\mathbf{J}^t\) through a
dielectric, of course the loss tangent of the dielectric can degrade the
\(Q\)-factor -- here, a concern mostly when considering loading aqueous
samples. However, as noted in sec.~\ref{sec:SIimagJt}, a design that
directs \(\mathbf{J}^t\) through a conductor does have the disadvantage
of generating a portion of \(\mathbf{J}^t\) out of phase with the
magnetic field, leading to resistive losses.

Maxwell's equations explain the fundamentals of how electric and
magnetic fields form, whether in a resonator or waveguide and how they
are affected by the incorporation of coupling devices or other
perturbations to the resonator device.

\subsection{Predicting Resonator Efficiency from Eigenmode
Simulations}\label{predicting-resonator-efficiency-from-eigenmode-simulations}

A design optimizes the performance of a resonator for \gls{esr} not by
optimizing the \(Q\), but rather the resonator efficiency parameter,
(\(\Lambda\))\citep{Froncisz1982, Mett2008DieMicRes}. The efficiency
parameter explicitly displays the average magnetic field generated over
a particular space (in this case the volume of an \gls{odnp} sample
capillary) relative to how efficiently power was delivered to the
resonator to excite such a field -- \emph{i.e.}:
\begin{equation}\protect\phantomsection\label{eq:Lambda}{\displaystyle \Lambda = \frac{B_{1}}{2\sqrt{P_{loss}}} \approx
\frac{\mu_{0}\sqrt{Q}}{V_s\sqrt{4\pi\nu_{0}}}
\iiint_{sample}{H_{1,\perp}(\mathbf{r})dV}}\end{equation}

where \(H_{1,\perp}\) indicates the magnitude of the microwave magnetic
field perpendicular to the static magnetic field (not discussed here,
but a key component of the \gls{esr} experiment, and typically denoted
as \(B_0\)), and where eq.~\ref{eq:Lambda} is specifically valid for a
critically coupled resonator loaded with 1~J of stored energy.

The initial purpose of the efficiency parameter in our investigation
ensured that any additional material (solenoid, transmission line, etc)
didn't greatly upset the projected fields achievable across the sample's
location in the device.

The efficiency parameter is experimentally meaningful when put into the
context of the resonator's degree of coupling while investigating
coupled designs.

The following results begin with an appraisal of the quality of various
poorly coupled designs -- \emph{i.e.} those with \(|\beta-1|\gg 0\). To
provide a controlled comparison, we define
\begin{equation}\protect\phantomsection\label{eq:LambdaCrit}{{\Lambda_{critical} = \Lambda\sqrt{\frac{Q_{u}}{{2Q}_{c}}} =
\Lambda\sqrt{\frac{\beta + 1}{2}}}}\end{equation} to approximate the
\(\Lambda\) that would be achieved \emph{after} the coupling device is
adjusted to achieve critical coupling. In particular, note that
eq.~\ref{eq:LambdaCrit} accounts for the additional radiative losses
(\emph{cf.} eq.~\ref{eq:Qbreakdown}) involved in increasing \(\beta\) or
the reduced radiative losses involved in decreasing \(\beta\) in order
to achieve a critically coupled resonator with \(\beta=1\), \emph{i.e.}
\(Q_c=Q_u/2\). In other words, it is equivalent to eq.~\ref{eq:Lambda}
with \(Q_u/2\) substituted in place of whatever \(Q_c\) the design
actually presents.

By reciprocity, the resonator's \(\Lambda\) and effective coupled
\(B_{1}\) efficiency gives sensitivity as a detector for identifying
coupling schemes that generate nearby resonant modes which intrude or
impede the desired mode and fields of an investigated design. While we
want to highlight the benefits of viewing the fields and the bridge
\gls{hfss} eigenmode provides for navigating the incorporation of a
coupling device with a particular resonator design, parameters that
serve as a quick reference for a design's potential capabilities are
useful.

\[\left\langle H_{1,y,mag} \right\rangle = \frac{1}{V_{sample}} \iiint_{sample}{|H_{1,y}|} dV\]

\[H_{1,y,var} =
\frac{1}{V_{sample}}
\iiint_{sample}{
\left(|H_{1,y}|- \left\langle H_{1,y,mag} \right\rangle\right)^2
} dV\]

Determining the variance of the magnitude of the magnetic field's
strength in the volume of the sample capillary alongside the resonator's
efficiency over the same sample volume supplements our abilities to
track and monitor the desired and nearby in frequency resonator field
patterns. These parameters alongside the \(B_1\) efficiency, degree of
coupling, and reflection coefficient projections enable the relative
rating of resonator designs against each other, useful for comparing all
designs within and between the two subgroups of uncoupled and coupled
designs. Tracking the changes across different designs in both the
variance of the field strengths and the projections when critically
coupled is useful for determining the perturbations like coupling device
additions which generate undesired field patterns capable of
hybridization with the desired resonator cavity mode. Being able to
reference these parameters has helped highlight in-effective resonator
designs which may have undesired solenoid incorporation, a coupling
device inclusion disruptive to the TE\(_{102}\) mode particularly near
the sample, and/or a design incapable of adjustment or improvement.

\subsection{Nearby Modes Determine How Design Changes Affect Field
Profiles}\label{nearby-modes-determine-how-design-changes-affect-field-profiles}

\gls{fem} simulations serve as useful tools for designing microwave
resonant structures. However, design of novel practical resonators calls
for (1) an intuitive understanding of how alterations to a design will
change the shape of the electromagnetic fields (\emph{i.e.} the field
profiles) and (2) an understanding of which designs are more susceptible
to imperfections in machining. Perturbation theory teaches that the
field profiles of neighboring modes contain vital information that can
answer both questions.

Perturbation theory predicts how the frequencies and field patterns of a
cavity's eigenmodes will shift when the cavity's geometry has been
altered or deformed. Perturbations are a change in the cavity's overall
physical structure; most commonly through the introduction,
substitution, or subtraction of a metallic or dielectric material. Such
changes can be either (1) deliberate changes introduced to the design or
(2) accidental changes arising from machining imperfections. Treatments
of cavity perturbation usually stop at the first-order shift in
resonance frequency that arises when a volume is removed from the cavity
\citep{Pozar2012CavityPerturbation}:
\begin{equation}\protect\phantomsection\label{eq:slater}{\omega-\omega_0\approx
\omega_0 \frac{\iiint_{\Delta V}{\mu|\mathbf{H}_0|^2
-\epsilon|\mathbf{E}_0|^2} dV}{\iiint_{V_0}{\mu|\mathbf{H}_0|^2
+\epsilon|\mathbf{E}_0|^2} dV}}\end{equation} where \(\mathbf{E}_0\) and
\(\mathbf{H}_0\) are the fields of the unaltered mode, \(V_0\) is the
volume of the unaltered cavity, and \(\Delta V\) is the volume removed
from the cavity. However, the same framework also describes how the
field profiles change, and accounting for these field changes in turn
refines the frequency beyond eq.~\ref{eq:slater}. In particular, the
field profiles can be represented to first order as hybridization with
other eigenmodes of the original design. Specifically
\citep{Meidlinger2009GenPerThe, Brackebusch2011CalHigFre, Brackebusch2012ImpAspEig},
\begin{equation}\protect\phantomsection\label{eq:fullEset}{\tilde{\mathbf{E}}_i=\mathbf{E}_i +
\sum_{j\ne i}{a_{i,j}\mathbf{E}_j}}\end{equation} where the set
\(\mathbf{E}_i\) gives the fields of the original eigenmodes and
\(\tilde{\mathbf{E}}_i\) gives the fields of the design after alteration
(whether deliberate or accidental). Note that eq.~\ref{eq:fullEset} is
equally true for magnetic (\(\mathbf{B}\)) fields, as well as electric
(\(\mathbf{E}\)) fields, and relies only on the general fact that the
eigenmodes (\(\mathbf{E}_i\) or \(\mathbf{B}_i\)) form a complete
orthonormal set.

Assuming one has designed a particular mode of interest to have an
important set of properties (\emph{e.g.} a strong magnetic field at the
sample, for the purpose of \gls{esr}) one then seeks to (1) introduce
alterations (\emph{e.g.} to introduce wires for
\ifglsused{nmr}{an}{a} \gls{nmr} probe's inductor) that minimize the
values of the \(a_{j}\) and/or (2) choose a design where the forseeable
alterations (\emph{e.g.} due to low machining tolerances) are expected
to result in minimal \(a_{j}\). To first order in the changes to the
fields, established theory gives
\begin{equation}\protect\phantomsection\label{eq:alpha}{a_{i,j} = \frac{\alpha_{ij}}{(\omega_{i}^{2} - \omega_{j}^{2})}
.}\end{equation} where \(\alpha_{ij}\) generally comprises the dot
products between the fields of the \(i^{th}\) and \(j^{th}\) modes,
integrated over the region where the design is altered
\citep{Meidlinger2009GenPerThe}. By way of
eqns.~\ref{eq:fullEset}, \ref{eq:alpha}, perturbation theory thus points
out two important principles: (1) small design alterations tend to blend
in the field profiles of nearby (close in frequency) modes; and (2) the
strength of this blending also depends on whether or not the fields of
the two modes are aligned over the region where the design is altered.

\section{Methods}\label{methods}

This study was performed using the ANSYS Electronics Desktop 2021 R1
(ANSYS \glsunset{edt}\acrshort{edt}) platform and its 3-dimensional high
frequency structure simulation (\glsunset{hfss}\acrshort{hfss})
software. The procedure for our approach to coupling design relies on
using an eigenmode solution type available within an \gls{hfss}
simulation. Each design requires a simulation setup such that once the
design is solved, a check is performed to ensure that each design is
converged on a set maximum delta frequency per pass, validating the
resonance frequencies of the determined modes and their solved fields.

As was desired, \gls{hfss} enables the expansion of a design along
multiple design dimensions independently, allowing for better
understanding of the mechanisms and effects of each physical adjustment
to the overall resonator design. This includes solving for a design
across multiple frequency ranges and joining the results. The effect of
varying a design parameter (in this case the pitch of the solenoidal
\gls{nmr} probe) was also studied, taking advantage of a script
developed for modifying the value of the specified design variable. The
processes above of producing and interpreting the selection of design
variants can be repeated with models incorporating the necessary
additions to a realistic design, including a coupling device and joined
waveguide.

This procedure of generating a base design with its different avenues of
variants is enabled by the eigenmode solution setup. For example, a
Python script was used to modify the `pitch' design parameter and
rapidly automate simulation of a range of designs with different
pitches. A `best design' can then be arrived at once each design
iteration has been processed and analyzed, a procedure also capable of
being automated as described below.

Python scripts also generated and acquired each design's simulation
results. With each valid solved design, scripts were developed to export
the fields as well as the complex frequencies and relevant vector field
values for each of the design's solved modes. Inherent to the eigenmode
solution setup, a limited number of total modes may be solved for in any
particular solution setup for a design. Thus using the same base design,
setups can be made with different starting frequencies to expand the
number of determined modes across a broader range of investigated
frequencies.

Inner dimensions of 21.65 mm x 30 mm x 43.3 mm were used for the
rectangular resonator based on the standing wave propagation function
that defines a rectangular resonator with the TE\(_{102}\) mode at a
resonance frequency of 9.8 GHz.\citep{Poole1996EleSpiRes} A thickness of
2 mm is used for copper objects (cavity and waveguide) to well exceed
copper's skin depth of \textasciitilde0.7 \(\mu\)m. Wall thicknesses are
also defined to generate more realistic external conditions for the
design as opposed to using a perfect electric conductor
(\glsunset{pec}\acrshort{pec}) boundary. Enabled within the eigenmode
simulation setup, a Perfectly Matched Layer
(\glsunset{pml}\acrshort{pml}) boundary is used to model the radiative
losses that arise from opening a design for the incorporation of a
coupling device.

\section{Results \& Discussion}\label{results-discussion}

Cavity resonators are physically hollow structures enclosed by
boundaries of a conducting material used to generate a specifically
desired standing electromagnetic field pattern at a particular resonance
frequency. Continuous wave \gls{esr} experiments routinely employ
cavities to generate intense \(B_1\) fields, and their use was
translated to \gls{odnp} spectroscopy. However, \gls{odnp} requires
high-sensitivity \gls{nmr} detection as well. Incorporating such a
high-sensitivity detector (or probe) into the \gls{esr} cavity
introduces a unique set of challenges. This motivates the development of
a unique approach that will likely prove fruitful across a wide range of
fields.

The methodology introduced here allows separation of resonator design
and coupling design into two parts. Therefore the next section focuses
on optimizing incorporation of a sensitive \gls{nmr} resonator inside an
uncoupled (no attached waveguide) resonator. The subsequent sections can
then focus on optimizing the coupling to the waveguide.

\subsection{Challenges to Meeting Field Orthogonality
Requirements}\label{sec:orthoReqs}

Standard modern low-field \gls{odnp} instrumental setups incorporate a
small saddle or hairpin \gls{nmr} probe into a cylindrical \gls{esr}
cavity \citep{Kaminker2015, Franck2013QuaCwOve, Guinness2025SepDetCha}.
Such setups enable \gls{rt} measurements of liquid samples. The small
saddle coil minimally perturbs the TE\textsubscript{011} cylindrical
mode employed in most X-band \gls{esr} instrumentation \citep{Doty2007}.

Crucially, this preserves the spatial separation of the magnetic and
electric microwave fields inside the cylindrical resonator, offering
excitation (in fact saturation) of the \gls{esr} transition, while
avoiding heating of liquid aqueous samples.

Unfortunately, previously published work makes it clear that the small
hairpin loop design (fig.~\ref{fig:ProbeMagFieldsDrawing}(a) and
fig.~\ref{fig:ProbeMagFieldsDrawing}(b)) suffers from very inefficient
use -- and detection -- of \gls{rf} magnetic fields
\citep{Guinness2025SepDetCha}. Confounding factors of low volume samples
and the low magnetic fields required for liquid-state \gls{odnp} demand
new designs that accommodate improved \gls{nmr} sensitivity. This, in
turn, requires more efficient use of \gls{rf} magnetic fields provided
by a coil design other than a saddle coil or hairpin loop.

\begin{figure*}
\centering
\includegraphics[width=6.5in,height=\textheight,keepaspectratio,alt={Calculated
rf magnetic fields of hairpin and solenoidal NMR probes. The hairpin is
shown from the side (a) and above (b), and the solenoid from the side
(c) and above (d). A quartz tube surrounds the water sample in each
coil. Circles and crosses indicate fields toward and away from the
viewer, respectively.}]{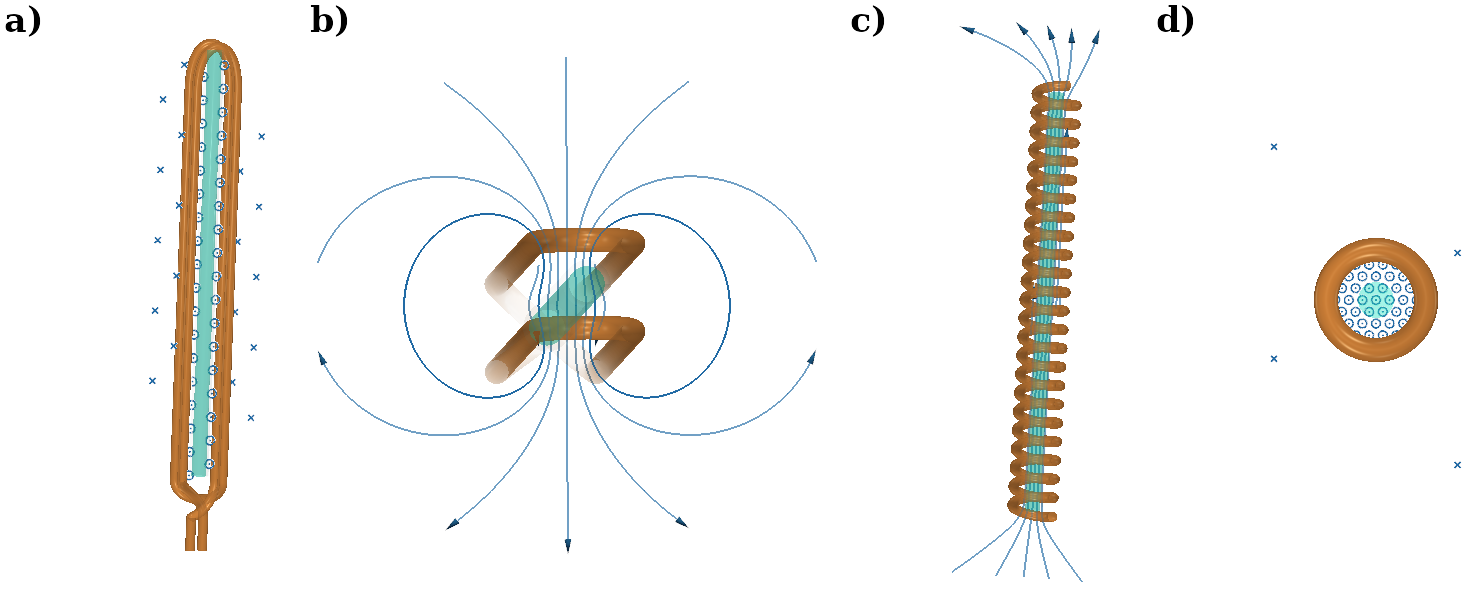}
\caption{Calculated \gls{rf} magnetic fields of hairpin and solenoidal
\gls{nmr} probes. The hairpin is shown from the side \textbf{(a)} and
above \textbf{(b)}, and the solenoid from the side \textbf{(c)} and
above \textbf{(d)}. A quartz tube surrounds the water sample in each
coil. Circles and crosses indicate fields toward and away from the
viewer, respectively.}\label{fig:ProbeMagFieldsDrawing}
\end{figure*}

It is known that a solenoidal coil tightly wrapped around the sample
would provide a much larger \gls{nmr} signal by better concentrating the
\gls{rf} magnetic field into the sample volume
\citep{Hoult1976SigRatNuc, Guinness2025SepDetCha}. A simple Biot-Savart
calculation (fig.~\ref{fig:ProbeMagFieldsDrawing}(c) and
fig.~\ref{fig:ProbeMagFieldsDrawing}(d)) shows that a solenoid more
effectively focuses magnetic field energy on the sample, as opposed to
the hairpin loop, which spends a great deal of magnetic field energy on
the return flux outside the sample volume. (The marker density in
fig.~\ref{fig:ProbeMagFieldsDrawing} reflects relative field strengths
calculated by Magpylib \citep{Ortner2020Magpylib}, with field intensity
clipped to a maximum threshold.) Recent literature also emphasizes that
the low inductance of the hairpin loop dramatically exacerbates this
problem. With a low-inductance coil like a hairpin loop, magnetic field
energy also diverts into parasitic inductances inside the circuitry
(located outside the microwave cavity) that impedance matches the coil
to the \gls{rf} transmission line \citep{Guinness2025SepDetCha}.

Unfortunately, simple addition of a solenoid around the sample inside a
cylindrical TE\textsubscript{011} cavity drastically perturbs the
microwave fields. This scheme generates heating (significant \(E\)
field) and concomitant degradation of the \(Q\) factor. In fact,
insertion of a simple 26~\gls{awg} helix into a cylindrical Bruker
high-sensitivity resonator degrades the \(Q\) factor by more than an
order of magnitude (direct observation by the authors). Ultimately,
\gls{odnp} (which requires very strong microwave magnetic fields) cannot
be performed inside such a low-\(Q\) microwave resonator.

\begin{figure*}
\centering
\includegraphics[width=6.5in,height=\textheight,keepaspectratio,alt={Side-view
slices of the cylindrical cavity show the electric field without an NMR
probe (a), with a hairpin probe (b), and with a solenoidal probe (c).
The bottom row shows the corresponding magnetic fields (d-f). Green
dimensioning arrows mark the position of the sample (0.6~mm in diameter
and 15~mm long, centered in the cavity). The solenoidal probe perturbs
both fields near the sample on the cavity
axis.}]{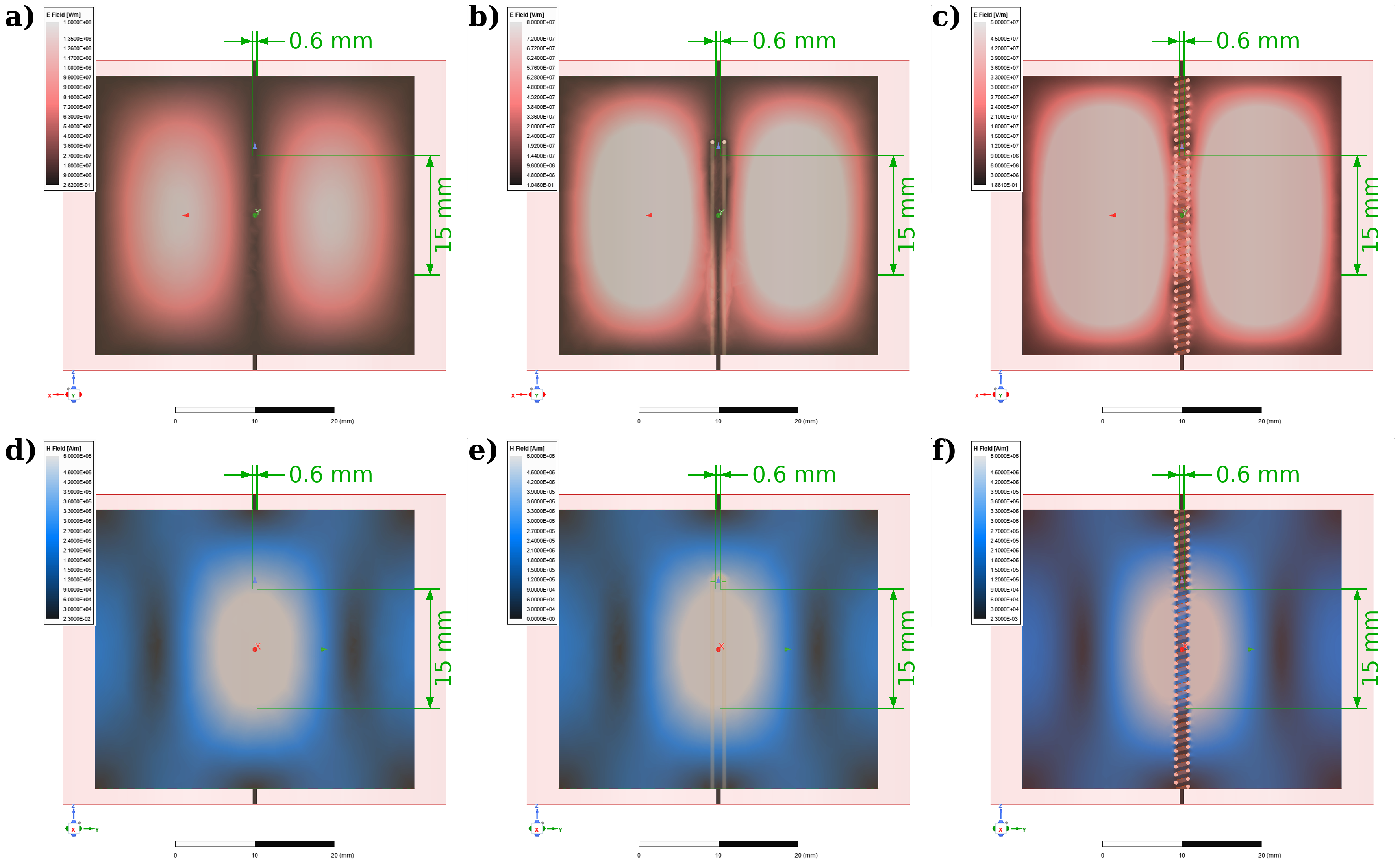}
\caption{Side-view slices of the cylindrical cavity show the electric
field without \ifglsused{nmr}{an}{a} \gls{nmr} probe \textbf{(a)}, with
a hairpin probe \textbf{(b)}, and with a solenoidal probe \textbf{(c)}.
The bottom row shows the corresponding magnetic fields \textbf{(d-f)}.
Green dimensioning arrows mark the position of the sample (0.6~mm in
diameter and 15~mm long, centered in the cavity). The solenoidal probe
perturbs both fields near the sample on the cavity
axis.}\label{fig:EandHfieldsfor_3probes_cylcav}
\end{figure*}

\gls{hfss}'s eigenmode solver can model the insertion of the wires used
for the \gls{nmr}'s \gls{rf} probe. Such solutions illustrate the
solenoid's deleterious effects on the fields of the cylindrical
TE\textsubscript{011} mode
(fig.~\ref{fig:EandHfieldsfor_3probes_cylcav}(c),
fig.~\ref{fig:EandHfieldsfor_3probes_cylcav}(f)). They show a spatial
oscillation that clearly resembles the self-resonant microwave helical
modes of the solenoid
\citep{Barr2022SloWavLon, Dorio2012MulEleRes, Pearlman1967, S.Taleb1990VerXbaEle, SchmalbeinEndSpeUsi1972, SidabrasExtElePar2019, Volino1968, Webb1962}.
In particular, this oscillation causes hot-spots with significant
electric field intruding on the sample position
(fig.~\ref{fig:EandHfieldsfor_3probes_cylcav}(c)). A similar analysis of
a hairpin loop coil shows how it avoids introducing such hot-spots
(fig.~\ref{fig:EandHfieldsfor_3probes_cylcav}(b)). In addition to
changes to the electric field, the simulations also reveal an
inhomogeneous magnetic field at the sample's location
(fig.~\ref{fig:EandHfieldsfor_3probes_cylcav}(f)), again resembling the
field pattern of the helical mode and again not present for the empty
cavity (fig.~\ref{fig:EandHfieldsfor_3probes_cylcav}(d)) or hairpin loop
(fig.~\ref{fig:EandHfieldsfor_3probes_cylcav}(e)).

Thus, many problems introduced by incorporation of the solenoid seem to
arise from the hybridization of the TE\textsubscript{011} mode with the
self-resonant helical modes. These problems include the sample heating,
the low \(Q\)-factor, and the microwave magnetic field inhomogeneities.
In the specific context of \gls{esr}, this hybridization resembles,
\emph{e.g.} the hybridization between a self-resonant dielectric
cylinder and a cylindrical cavity \citep{Mett2008DieMicRes}. (This is
called ``coupling'' in this and other previous literature, and referred
to exclusively as ``hybridization'' here, as elsewhere
\citep{Pham2025SpeTheNon, Rapidis2019ChaHAYAxi, Stern2019AvoModCro}, to
distinguish from coupling to the transmission line.) Notably, this
hybridization allows a silent mode to influence the mode actively
coupled to the transmission line, even when the silent mode does not
itself accept power from the transmission line
\citep{Mett2008DieMicRes}. The magnetic field vectors of the helical
mode, like the magnetic field vectors of the TE\textsubscript{011} mode,
orient primarily along the \(z\) axis (up and down in
fig.~\ref{fig:EandHfieldsfor_3probes_cylcav}). Perturbation theory
(eq.~\ref{eq:alpha}) suggests that such alignment (which gives rise to a
significant dot product in the vicinity of the helix) encourages the
hybridization between the two modes. Thus, we can hypothesize that
breaking this alignment (\emph{i.e.} making the fields orthogonal) will
also prevent hybridization.

Indeed, existing resonator designs from the literature successfully
achieve parallel functionalities from modes or components employing
orthogonal fields
\citep{folliNovelDualMode2020, Avdievich2001MulProEPR, He2021}.

In particular, a dual-mode TM\textsubscript{110}/TM\textsubscript{010}
resonator illustrates a design capable of generating 2 orthogonal modes
nearby in resonance frequency, while a modified TM\textsubscript{110}
resonator using a solenoidal \gls{rf} probe enables \gls{endor}
capabilities \citep{Zweygart1994TM110ENDOR}. It is also worth noting
that such orthogonalization helps prevent not only hybridization of
undesired mode patterns, but also a simpler effect (also evident in
fig.~\ref{fig:EandHfieldsfor_3probes_cylcav}(f)) where the solenoid's
conductors -- which wrap around the sample perpendicular to the \(B_1\)
field -- introduce the possibility of eddy currents that shield much of
the magnetic field from penetrating the sample.

Thus both theory and literature support the hypothesis that a
high-sensitivity \gls{esr} resonator can incorporate a high-sensitivity
\gls{nmr} resonator as long as the fields for the \gls{mw}
(\glsunset{esr}\acrshort{esr}) and \gls{nmr}
(\glsunset{rf}\acrshort{rf}) remain orthogonal. While a cylindrical
TM\textsubscript{110} does minimize the mode hybridization between the
resonant modes of the helix and rectangular cavity
\citep{Zweygart1994TM110ENDOR}, the rest of the present work focuses on
the TE\textsubscript{102} mode of a rectangular cavity. Like the
TE\textsubscript{011} mode of the cylindrical resonator cavity, the
rectangular TE\textsubscript{102} mode generates a microwave magnetic
field (\(B_1\)) maximum aligned along the center of the resonator. (The
\(B_1\) maximum lies in a central plane, whereas the cylinder provides a
\(B_1\) maximum along the central axis.) One part of the motivation
behind this design is that it allows straightforward incorporation of
dielectric field focusing elements in future designs. A second part of
the motivation is that the analytical solution for the
TE\textsubscript{102} mode shows that the dimension corresponding to the
``0'' index, which determines the height of the magnetic field, can be
made arbitrarily long/tall. Thus, a sample could be made arbitrarily
long, yielding improved concentration sensitivity
\citep{Borbat1997MulTwoFou}.

\begin{figure}
\centering
\includegraphics[width=3.25in,height=\textheight,keepaspectratio,alt={Simulated
fields of the TE102 mode (9.80~GHz) with the axis of the solenoid
parallel to the magnetic field of the cavity. Two perpendicular slices
through the center of the cavity show the magnitude of the electric
field (the real part of the E phasor, in V/m when net energy of the
cavity is scaled to 1~J) (a) and the magnitude of the magnetic field
(the imaginary part of the H phasor, in A/m) (b). Faint gridlines mark
2~mm intervals. The solenoid appears where its windings cross the
slices.}]{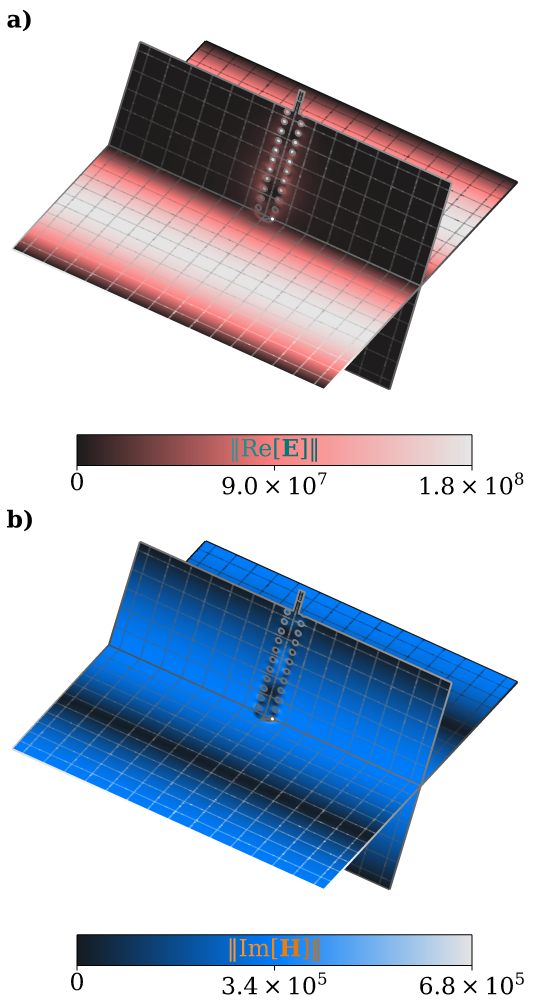}
\caption{Simulated fields of the TE\textsubscript{102} mode (9.80~GHz)
with the axis of the solenoid parallel to the magnetic field of the
cavity. Two perpendicular slices through the center of the cavity show
the magnitude of the electric field (the real part of the \(E\) phasor,
in V/m when net energy of the cavity is scaled to 1~J) \textbf{(a)} and
the magnitude of the magnetic field (the imaginary part of the \(H\)
phasor, in A/m) \textbf{(b)}. Faint gridlines mark 2~mm intervals. The
solenoid appears where its windings cross the
slices.}\label{fig:solenoidParallel}
\end{figure}

\begin{figure}
\centering
\includegraphics[width=3.25in,height=\textheight,keepaspectratio,alt={Simulated
fields of the next eigenmode of the model in fig.~ (10.30~GHz, with a Q
of about 700), with the electric field (a) and the magnetic field (b)
visualized in the same fashion. This is the helical mode that hybridizes
with the TE102 to generate the field patterns shown in
fig.~.}]{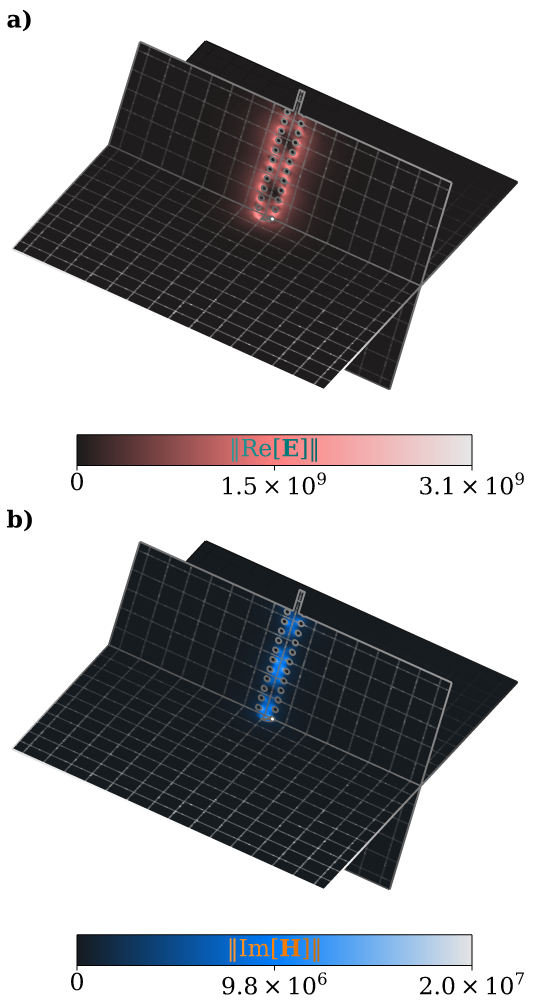}
\caption{Simulated fields of the next eigenmode of the model in
fig.~\ref{fig:solenoidParallel} (10.30~GHz, with a \(Q\) of about 700),
with the electric field \textbf{(a)} and the magnetic field \textbf{(b)}
visualized in the same fashion. This is the helical mode that hybridizes
with the TE\textsubscript{102} to generate the field patterns shown in
fig.~\ref{fig:solenoidParallel}.}\label{fig:solenoidHelical}
\end{figure}

\begin{figure}
\centering
\includegraphics[width=3.25in,height=\textheight,keepaspectratio,alt={Simulated
fields of the TE102 mode (9.80~GHz) with the axis of the solenoid
perpendicular to the magnetic field of the cavity, with the electric
field (a) and the magnetic field (b) visualized in the same fashion as
fig.~.}]{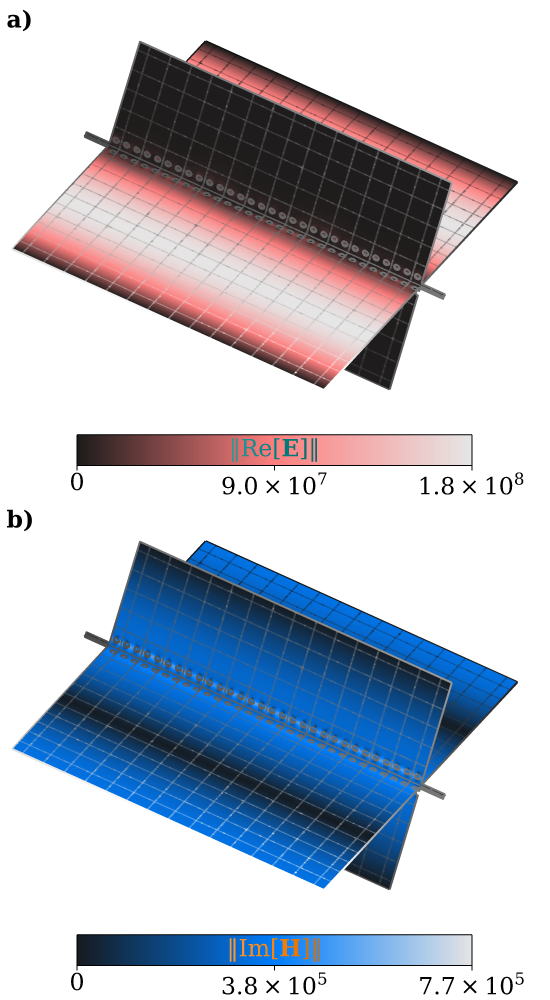}
\caption{Simulated fields of the TE\textsubscript{102} mode (9.80~GHz)
with the axis of the solenoid perpendicular to the magnetic field of the
cavity, with the electric field \textbf{(a)} and the magnetic field
\textbf{(b)} visualized in the same fashion as
fig.~\ref{fig:solenoidParallel}.}\label{fig:solenoidPerp}
\end{figure}

Perhaps most importantly, a rectangular cavity in the
TE\textsubscript{102} mode offers the opportunity for a controlled test
of the hypothesis that orthogonality of the \gls{rf} (solenoid) and
microwave (\(B_1\)) fields minimizes disruption to the field profile.
Because the \(B_1\) maximum lies along a plane rather than a line (as in
the cylindrical TE\textsubscript{011}), the rectangular
TE\textsubscript{102} mode provides 2 orthogonal orientations where a
capillary sample can sit, both in the region of maximum \(B_1\)
(figs.~\ref{fig:solenoidParallel}, \ref{fig:solenoidPerp}). Thus, it
offers two potentially sensible orientations along which to introduce
the solenoid probe. A solenoid placed parallel to the \(B_1\) field
direction shows significant hybridization with the helical mode
(fig.~\ref{fig:solenoidParallel}(a), fig.~\ref{fig:solenoidParallel}(b))
quite similar to the behavior seen in the cylindrical cavity
(fig.~\ref{fig:EandHfieldsfor_3probes_cylcav}(b),
fig.~\ref{fig:EandHfieldsfor_3probes_cylcav}(f)). (Note that in
figs.~\ref{fig:solenoidParallel}, \ref{fig:solenoidPerp}, and elsewhere,
the direction of the \(B_1\) field can be inferred by the fact that it
circulates around the \(E\) field.) For reference, the helical mode
itself is shown in fig.~\ref{fig:solenoidHelical}. In contrast, a helix
placed perpendicular to the \(B_1\) field direction introduces far less
hybridization and preserves the unperturbed TE\textsubscript{102} mode
with greater fidelity (fig.~\ref{fig:solenoidPerp}(a),
fig.~\ref{fig:solenoidPerp}(b)).

\subsection{The Parametric Mode Map as a Guide to Avoiding
Hybridization}\label{sec:avoidHybr}

Resonator cavities produce other transverse electric/magnetic mode(s)
beyond the modes they are designed for that appear at their own
respective resonance frequencies. For example, the solenoid itself
behaves as a resonator whose helical modes can interact with the modes
of the resonator, often in undesirable ways.
Fig.~\ref{fig:solenoidHelical} already introduces periodically-lobed
helical resonant modes. Hybridization of these modes with the
TE\textsubscript{102} also develops in fig.~\ref{fig:solenoidParallel},
fig.~\ref{fig:EandHfieldsfor_3probes_cylcav}(f),
fig.~\ref{fig:EandHfieldsfor_3probes_cylcav}(c). An \gls{fem} eigenmode
simulation (as offered by \gls{hfss}) can determine the location of
multiple modes in one solution, mapping all modes relative to helix
pitch.

\begin{figure}
\centering
\includegraphics[width=3.25in,height=\textheight,keepaspectratio,alt={Map
of resonant modes from 9.1 to 10.75~GHz for solenoids with various
pitches (uncoupled resonator). Each datapoint from the HFSS simulation
appears as four overlapping boxes centered on the resonance frequency,
with widths of \textbackslash Delta\textbackslash nu (eq.~),
6\textbackslash Delta\textbackslash nu, 8\textbackslash
Delta\textbackslash nu, and 10\textbackslash Delta\textbackslash nu. As
the width of a box increases, the opacity of its fill decreases
proportionately. HFSS calculates eigenmodes at discrete helix pitches,
while the algorithm described in the text interpolates lines between
those discrete modes to estimate their behavior as a continuous function
of pitch. The vertical blue line near 9.2~GHz is a TE111 mode. The
vertical purple mode near 9.8~GHz is the desired TE102 resonant mode.
The grey-dashed lines indicate diabats (see text). For example, the
roughly vertical grey dashed curve starting slightly before 9.4~GHz and
ending slightly after 9.9~GHz that crosses the lower orange, chartreuse,
and upper orange lines is a diabat corresponding to the TM111 mode. The
modes extending approximately horizontally across the figure are the
helix modes of the solenoid. These helical modes can be identified by
the number of electric field lobes that they comprise. From top to
bottom: the diabat connecting the orange and chartreuse lines is the 3
lobed mode, the blue/aqua line is the 4 lobed mode, and the diabat that
crosses between the chartreuse line and the lower orange line is the 5
lobed mode. Lower horizontal lines are subsequent helical
modes.}]{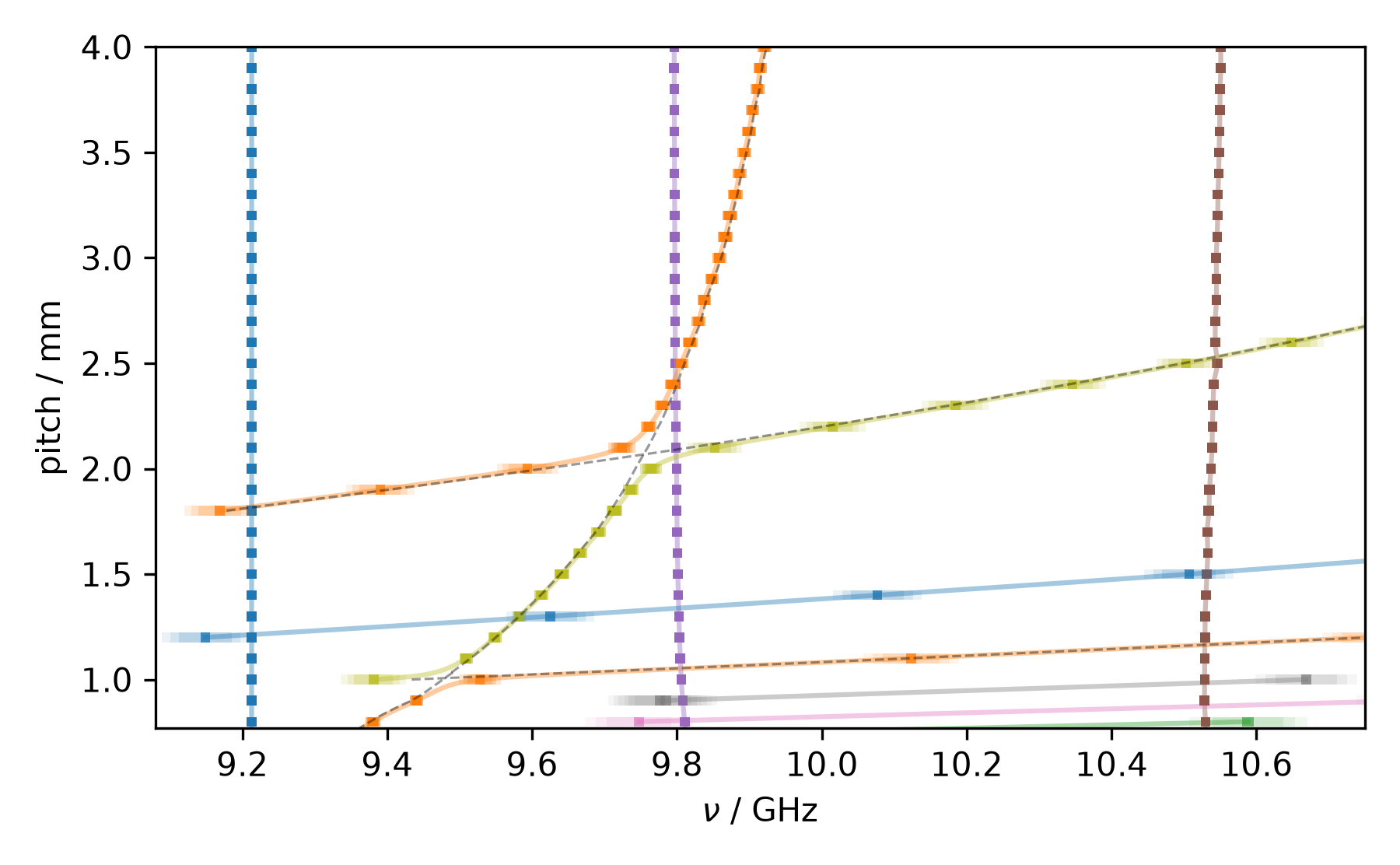}
\caption[Map of resonant modes from 9.1 to 10.75~GHz for solenoids with
various pitches (uncoupled resonator).]{\textbf{Map of resonant modes
from 9.1 to 10.75~GHz for solenoids with various pitches (uncoupled
resonator).} Each datapoint from the \gls{hfss} simulation appears as
four overlapping boxes centered on the resonance frequency, with widths
of \(\Delta\nu\) (eq.~\ref{eq:Qfreqrelat}), \(6\Delta\nu\),
\(8\Delta\nu\), and \(10\Delta\nu\). As the width of a box increases,
the opacity of its fill decreases proportionately. \gls{hfss} calculates
eigenmodes at discrete helix pitches, while the algorithm described in
the text interpolates lines between those discrete modes to estimate
their behavior as a continuous function of pitch. The vertical blue line
near 9.2~GHz is a TE\textsubscript{111} mode. The vertical purple mode
near 9.8~GHz is the desired TE\textsubscript{102} resonant mode. The
grey-dashed lines indicate diabats (see text). For example, the roughly
vertical grey dashed curve starting slightly before 9.4~GHz and ending
slightly after 9.9~GHz that crosses the lower orange, chartreuse, and
upper orange lines is a diabat corresponding to the
TM\textsubscript{111} mode. The modes extending approximately
horizontally across the figure are the helix modes of the solenoid.
These helical modes can be identified by the number of electric field
lobes that they comprise. From top to bottom: the diabat connecting the
orange and chartreuse lines is the 3 lobed mode, the blue/aqua line is
the 4 lobed mode, and the diabat that crosses between the chartreuse
line and the lower orange line is the 5 lobed mode. Lower horizontal
lines are subsequent helical
modes.}\label{fig:MappingModesByFreqvPitchUncoupled}
\end{figure}

Every uncoupled design yields multiple eigenmode solutions. A simulation
that calculates the eigenmode as a function of a design parameter (here
the helix pitch) therefore determines the information needed to
calculate a two-dimensional mode map. This mode map visualizes not only
how altering the design parameter affects the resonance frequencies of
the modes, but also offers insight as to why two modes might appear to
hybridize for one setting of the parameter, but not for another. For
example, in fig.~\ref{fig:MappingModesByFreqvPitchUncoupled} we can see
how changing the solenoid's pitch affects the resonance frequency of a
TM\textsubscript{111} mode, causing the \gls{tm} mode to cross over the
TE\textsubscript{102} mode at a 2.4 mm helix pitch, significantly
hybridizing with and disrupting the fields of the TE\textsubscript{102}
mode for that particular design.

Changing the helix pitch inside the resonator significantly shifts the
resonance frequencies of both helical and hybridized helix--resonator
modes. The self-resonant helical modes that appear as a function of the
helix's pitch are lobes of E field around the helix, with oscillating
lobes and nodes of H field inside of the solenoid probe. Helical modes
with more lobes appear at smaller solenoid pitches in the \gls{mw}
frequency range of interest for the desired X band \gls{odnp} resonator.

This introduces multiple sets of potential modes nearby in frequency to
the desired resonator's TE102 mode, adding to the desire for a method to
isolate the location of the desired mode from any other resonant modes
that begin to appear nearby.

Two terms from molecular physics help in discussing these mode maps. An
\emph{adiabat} is an exact eigenmode of Maxwell's equations for one
particular design (here, one helix pitch). As the pitch changes, each
adiabat evolves continuously, but over the course of its evolution may
place field maxima and nodes in dramatically different places for
different pitches. A \emph{diabat} is instead a field pattern that we
can identify with a familiar solution of a simpler structure, such as a
\gls{te} or \gls{tm} mode of the empty rectangular cavity, or a helical
mode of the bare solenoid with a given number of lobes (that is, a given
slow-wave wavenumber). We assume that the adiabats arise from the
diabats through avoided crossings \citep{Stern2019AvoModCro}. As an
example from previous literature \citep{Mett2008DieMicRes}, we would
classify the ``parallel'' and ``perpendicular'' modes as adiabats, and
the dielectric and cavity modes as the diabats. Away from any avoided
crossing, each adiabat closely resembles a single diabat. Where the
frequencies of two coupled diabats approach each other, however, the
hybridization mixes their field patterns, so that the two adiabats bend
away from each other instead of crossing, and exchange their field
patterns across the crossing. The distance between the fields at the
point of crossing indicates the strength of the hybridization.

Notably, fig.~\ref{fig:MappingModesByFreqvPitchUncoupled} shows a
particularly strong and unexpected hybridization between the
TM\textsubscript{111} mode and one of the helical modes. This is of
practical concern, since the resulting adiabat draws closer in frequency
to -- and hybridizes with -- the desired TE\textsubscript{102} mode.

The \texttt{track-modes} command of the in-house script
\texttt{hfss\_py} generates the mode maps, taking its options (the data
file, plot limits, excluded modes, and the avoided crossings to fit)
from \texttt{hfss\_py.yaml} in the working directory. At each pitch,
\gls{hfss} returns several eigenmodes. The code joins eigenmodes at
successive pitches into a \emph{track}: a line in the plane of pitch and
frequency (through at most one eigenmode per pitch) along which we
assume that the frequency, \(Q\), and field pattern vary smoothly, so
that the eigenmodes it joins belong to the same mode. We assume that
each track corresponds to an adiabat, and the code seeks to follow the
curve of the avoided crossings. To extend all the tracks from one pitch
to the next, the code uses two standard tools of target tracking
\citep{BarShalom2001EstAppTra}. First, a Kalman filter
\citep{Kalman1960NewAppLin} keeps, for each track, an estimate of its
frequency and of how fast that frequency changes with pitch, along with
the uncertainty of each. It extrapolates these estimates to predict the
frequency at the next pitch. If/when the track matches to an eigenmode
at the predicted position, the model updates with a weighted average of
the prediction and the new frequency, weighting each by the inverse of
its uncertainty. Second, the code scores every possible pairing of a
track with an eigenmode at the next pitch, adding the squared difference
between the predicted and actual frequencies (in units of the predicted
uncertainty) to the change in two fingerprints that vary smoothly along
a mode (\(\log_{10} Q\) and the log of the average \(H_{1y}\)
magnitude). The Hungarian algorithm \citep{Kuhn1955HunMetAss} then finds
the one-to-one pairing with the lowest total score, so that all the
tracks compete for the eigenmodes at once. Further steps keep two tracks
that approach each other from swapping identities (unless their
fingerprints show a true crossing), link fast-moving helical modes that
the coarse sampling of pitch catches only a few times, and join tracks
across short gaps. The drawn line of each mode is a shape-preserving
piecewise-cubic Hermite (\glsunset{pchip}\acrshort{pchip}) interpolation
of its frequency versus pitch.

At each avoided crossing listed in the \gls{yaml}, the code models the
two tracked (adiabatic) modes \(\nu_\pm(p)\) as the eigenvalues of
\[\begin{pmatrix} \nu_1^2 & V \\ V & \nu_2^2 \end{pmatrix},\] where
\(\nu_1(p)\) and \(\nu_2(p)\) are the diabats, and the coupling \(V\) is
constant. With \(S = \nu_+^2 + \nu_-^2\) and \(D = \nu_+^2 - \nu_-^2\),
so that \(D^2 = (\nu_1^2-\nu_2^2)^2 + 4V^2\), each sampled pitch gives
the diabats \[\nu_{1,2} = \sqrt{\frac{S \pm \Delta}{2}},
\qquad
\Delta = \pm\sqrt{\max(D^2 - 4V^2, 0)},\] where the sign of \(\Delta\)
flips where the diabats cross. Within five samples of the closest
approach, cubic splines connect these sampled diabats, and the code
chooses \(V\) (between 0 and half the smallest \(D\)) and the sample gap
that holds the crossing to minimize their integrated squared curvature,
\(\int (\nu_1''^2 + \nu_2''^2)\,dp\). The minimum splitting is then
about \(V/\nu_0\), where \(\nu_0\) is the crossing frequency.

This fit also adjusts the initial \gls{pchip} curves. Where only one of
the two modes was measured, the code starts the other from its
\gls{pchip} extrapolation, then alternately refits \(V\) and those
unmeasured values for the smoothest diabats (holding all measured values
fixed) until \(V\) converges. Near the crossing, it then replaces the
\gls{pchip} curves with model adiabats, found by diagonalizing the
matrix above with the spline diabats; these pass through every sample,
but are smooth through the crossing, where interpolating the adiabats
directly would leave a kink. Away from the crossing, the \gls{pchip}
curves remain. Crossings that share a mode are fit in turn, with the
diabat from the earlier crossing standing in for the shared mode.

Both parts of the complex eigenfrequency
\(\tilde{\nu} = \nu + i\,\Delta\nu/2\) enter, but in different ways. The
tracking follows the real part, and uses the imaginary part only through
\(Q = \nu/\Delta\nu\) as a fingerprint. The drawn curves and the
avoided-crossing model use only the real part. Separate \gls{pchip}
interpolations of the real and imaginary parts, at matching pitches,
give the complex frequencies used to match coupled with uncoupled modes,
and to build the optional Lorentzian images.

The plots show \(Q\) as the width of each point. Each resonance is a box
(frequency along \(x\), pitch along \(y\)) whose width is its linewidth,
\(\Delta\nu = \nu/Q\), and which holds a fixed amount of ``pigment.'' A
broad, low-\(Q\) resonance therefore spreads its pigment thinly and
fades, while a narrow, high-\(Q\) one stays opaque. Four layers of the
same color, \(\Delta\nu\), \(6\Delta\nu\), \(8\Delta\nu\) and
\(10\Delta\nu\) wide, overlap to darken the center of each point.

\begin{figure}
\centering
\includegraphics[width=3.25in,height=\textheight,keepaspectratio,alt={Side
view of the electric field magnitude of the TE102 mode of the
symmetrical inductively coupled resonant cavity for the model with a 0.8
mm helix pitch. At this solenoid pitch, hybridization occurs between the
TE102 mode and the 7 lobed helix mode due to the close proximity of
their resonance frequencies. See fig.~ for the magnetic
field.}]{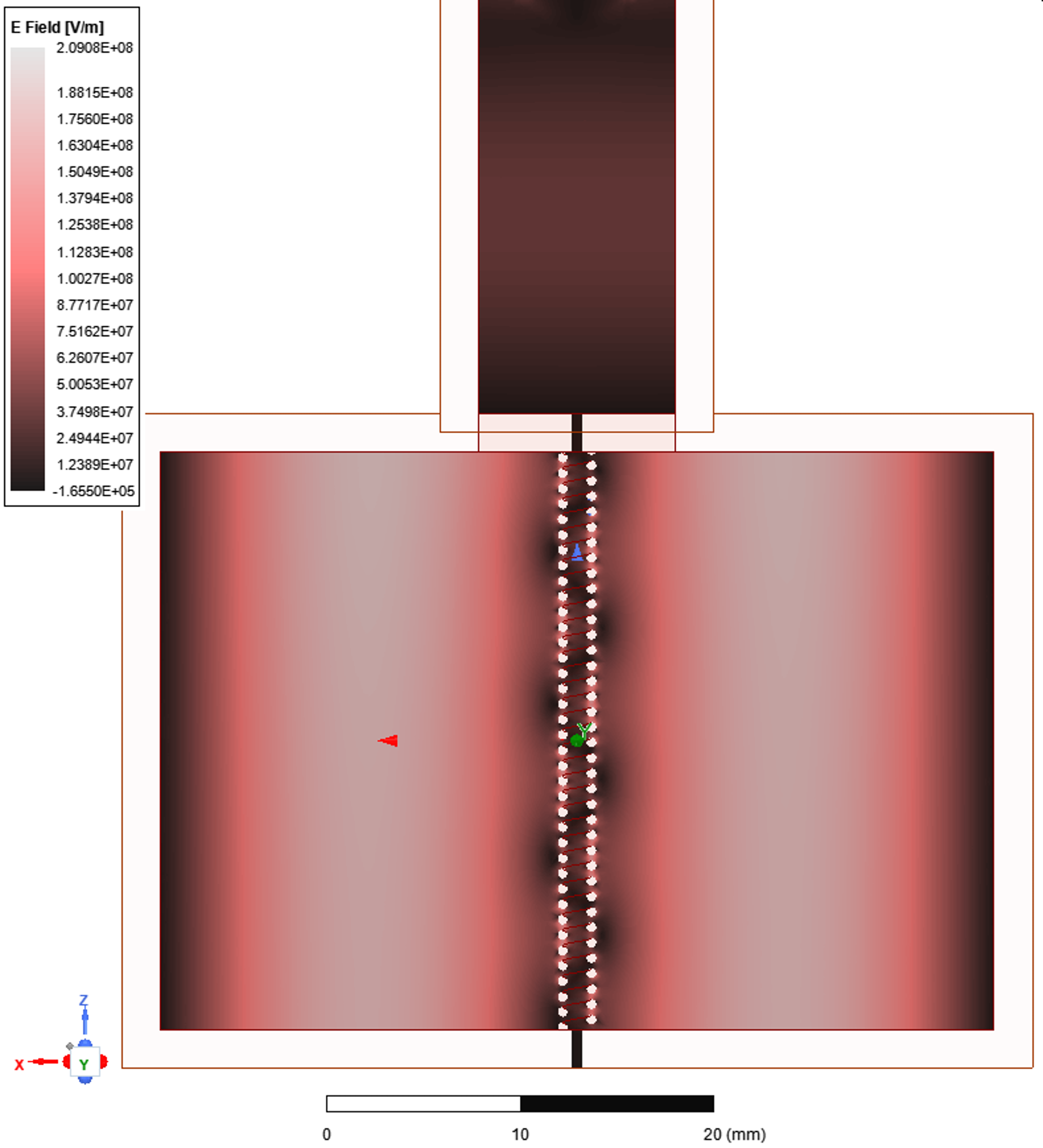}
\caption{Side view of the electric field magnitude of the
TE\textsubscript{102} mode of the symmetrical inductively coupled
resonant cavity for the model with a 0.8 mm helix pitch. At this
solenoid pitch, hybridization occurs between the TE\textsubscript{102}
mode and the 7 lobed helix mode due to the close proximity of their
resonance frequencies. See fig.~\ref{fig:BadPitch0p8mmCoupledH} for the
magnetic field.}\label{fig:BadPitch0p8mmCoupled}
\end{figure}

\begin{figure}
\centering
\includegraphics[width=3.25in,height=\textheight,keepaspectratio,alt={Magnetic
field magnitude concomitant with the electric field in
fig.~.}]{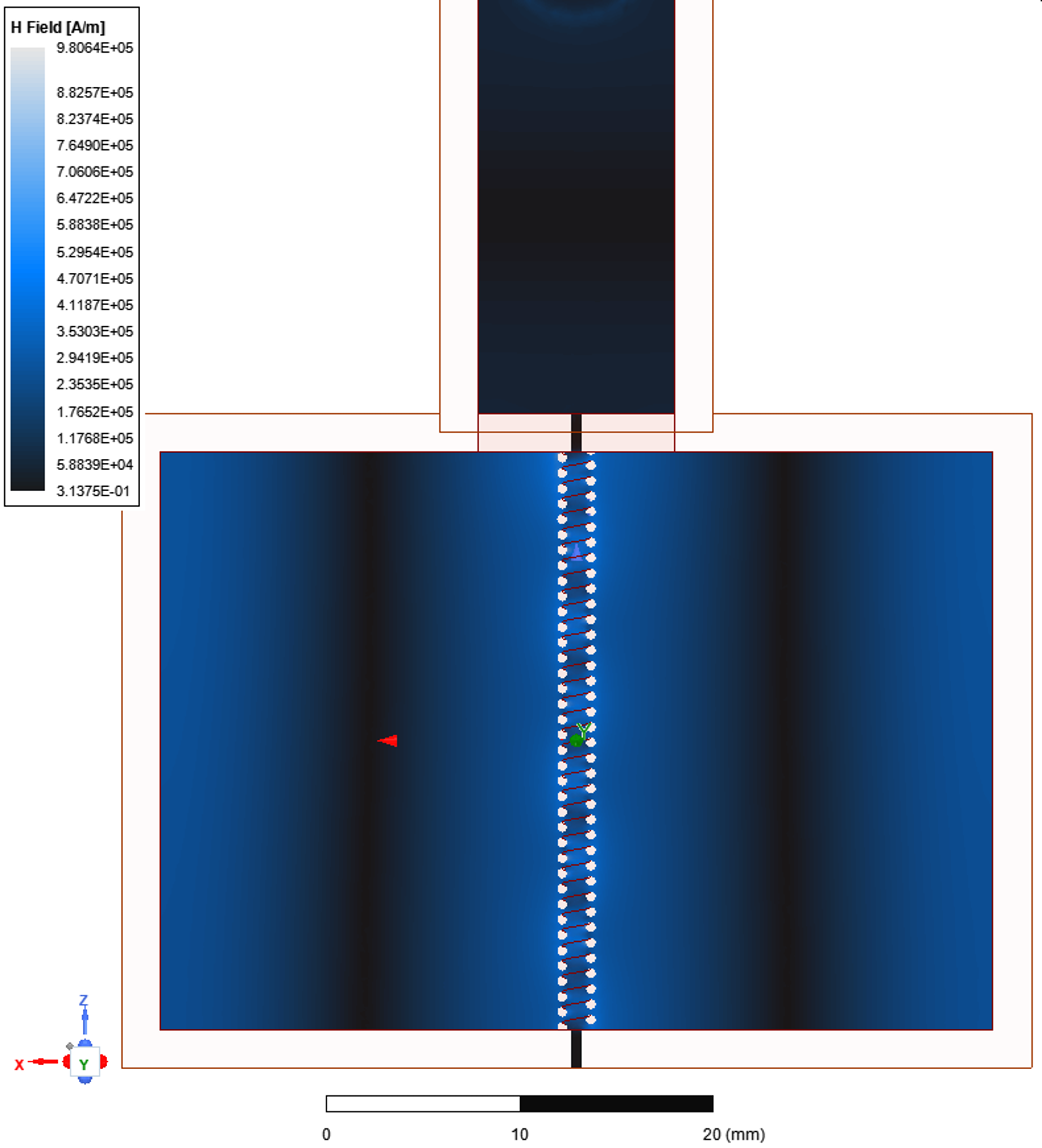}
\caption{Magnetic field magnitude concomitant with the electric field in
fig.~\ref{fig:BadPitch0p8mmCoupled}.}\label{fig:BadPitch0p8mmCoupledH}
\end{figure}

\begin{figure}
\centering
\includegraphics[width=3.25in,height=\textheight,keepaspectratio,alt={Side
view of the electric field magnitude of the TE102 mode of the
symmetrical inductively coupled resonant cavity model with a 1.7 mm
helix pitch. At this solenoid pitch, hybridization is deterred through a
lack of proximity with the resonance frequencies of the nearby helix
modes (3 and 4 lobed helix modes). See fig.~ for the magnetic
field.}]{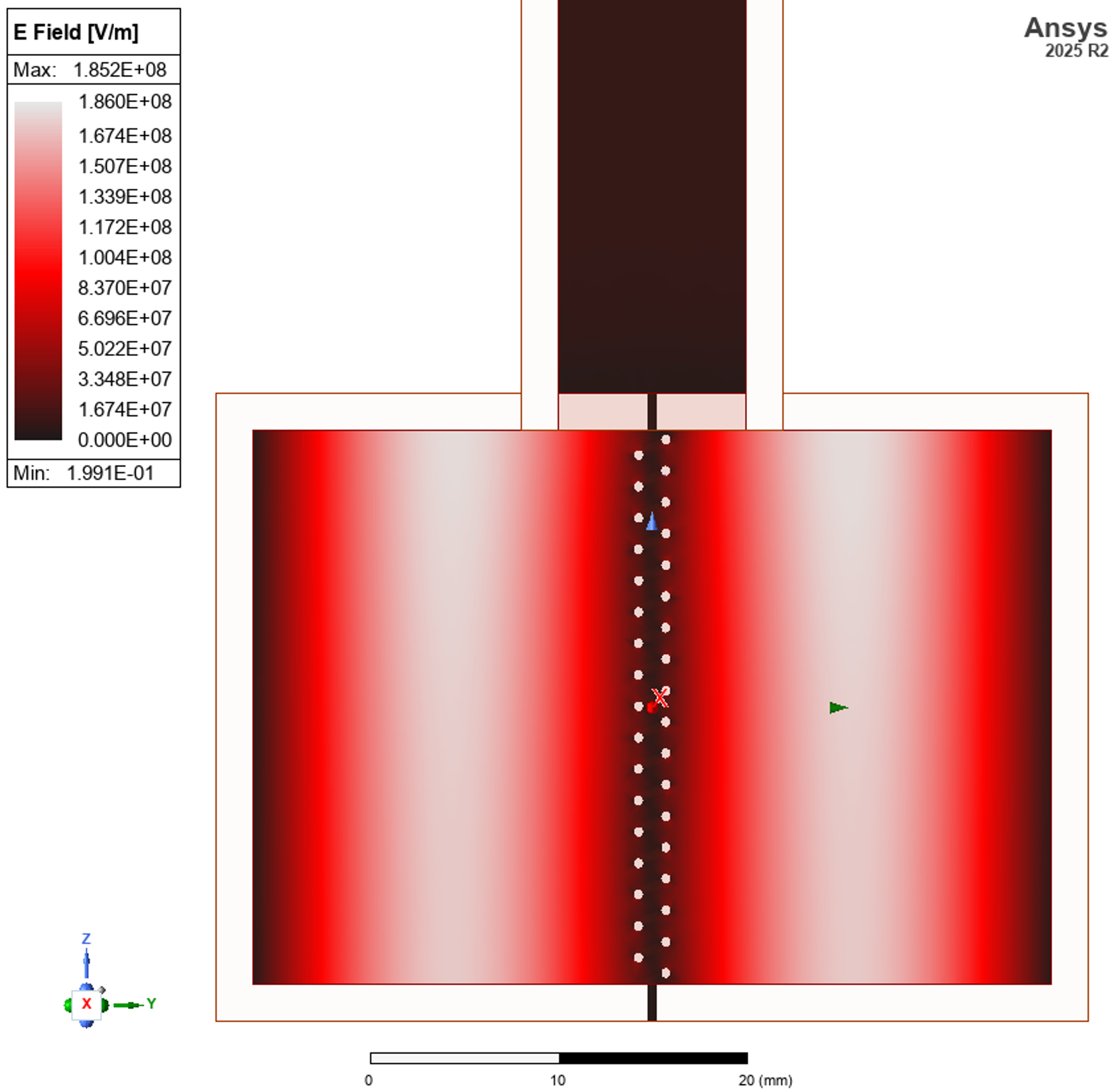}
\caption{Side view of the electric field magnitude of the
TE\textsubscript{102} mode of the symmetrical inductively coupled
resonant cavity model with a 1.7 mm helix pitch. At this solenoid pitch,
hybridization is deterred through a lack of proximity with the resonance
frequencies of the nearby helix modes (3 and 4 lobed helix modes). See
fig.~\ref{fig:GoodPitch1p7mmCoupledH} for the magnetic
field.}\label{fig:GoodPitch1p7mmCoupled}
\end{figure}

\begin{figure}
\centering
\includegraphics[width=3.25in,height=\textheight,keepaspectratio,alt={Magnetic
field magnitude concomitant with the electric field in
fig.~.}]{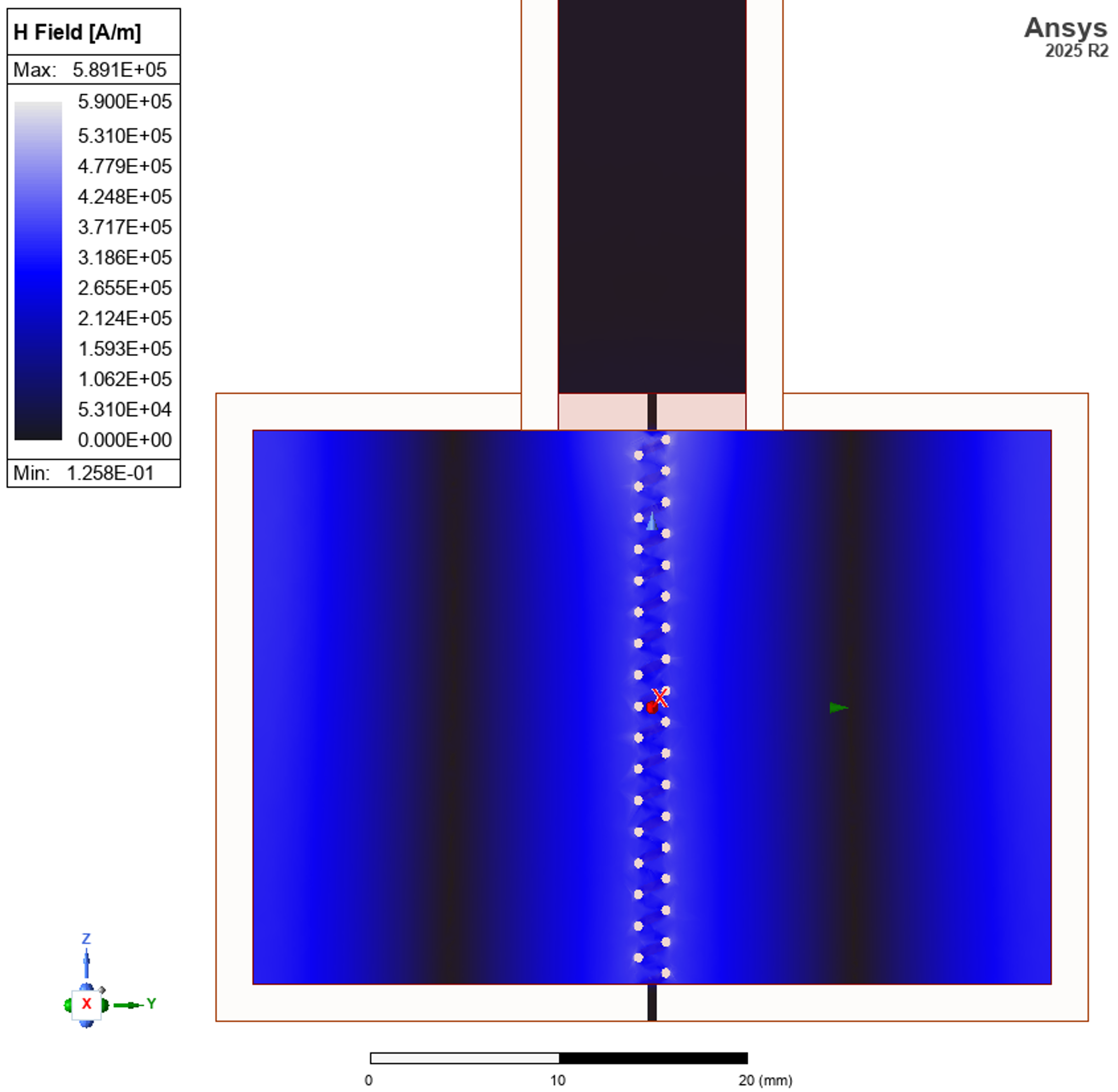}
\caption{Magnetic field magnitude concomitant with the electric field in
fig.~\ref{fig:GoodPitch1p7mmCoupled}.}\label{fig:GoodPitch1p7mmCoupledH}
\end{figure}

By finding helix pitch values where the resonance frequencies of these
undesired modes are shifted away from the desired TE\textsubscript{102}
resonator mode, we can control and minimize the degree of hybridization
between the TE\textsubscript{102} mode and these other undesired modes.

Because we can view the fields of the solved modes using the eigenmode
setup, a selection of unperturbed/less-perturbed TE102 modes can be made
visually while still locating a model with a helix pitch such that the
achievable magnetic field strength and \gls{nmr} sensitivity are still
acceptable.

These modes do appear to significantly disrupt the fields of any of the
cavity resonator's modes where they overlap in resonance frequency. The
figures above illustrate two such pitches. In one case
(figs.~\ref{fig:BadPitch0p8mmCoupled}, \ref{fig:BadPitch0p8mmCoupledH}),
a perturbation that admixes the nearby helix mode significantly changes
the field patterns of the TE\textsubscript{102} mode. In another case,
where the resonance frequency of the helix mode is further from the
resonance frequency of the TE\textsubscript{102} mode, the
TE\textsubscript{102} mode fields change much less
(figs.~\ref{fig:GoodPitch1p7mmCoupled}, \ref{fig:GoodPitch1p7mmCoupledH}).
Choice of helix pitch thus proves critical to \gls{odnp} applications.
\gls{odnp} applications require a homogeneous \(B\) field and minimal
\(E\) field at the center of the resonator. The design that shows
greater admixture of the helical mode
(figs.~\ref{fig:BadPitch0p8mmCoupled}, \ref{fig:BadPitch0p8mmCoupledH})
includes lobes of field along the central axis (where the \gls{odnp}
sample lies), resulting in less \(B\) field homogeneity and more \(E\)
field interaction with dielectrically lossy samples. Thus, the design in
fig.~\ref{fig:GoodPitch1p7mmCoupled} supports the \gls{odnp} application
much better.

\subsection{Eigenmode Simulations that Model Coupling to the
Transmission Line}\label{sec:couplingPower}

When power is supplied to a resonator, the radiative losses that arise
due to coupling halve the resonator's \(Q\) at critical coupling. We can
stay within the eigenmode setup as the \gls{pml} boundary available
through ANSYS \gls{hfss} can be used to model these external radiative
losses quite well. Doing so, we can examine multiple coupling schemes
including some unconventional waveguide incorporations with our
\gls{dnp} resonator design. All resonators require some method of
supplying power for the excitation of their modes. Once a realistic
active design is reached, the necessary next steps include the
incorporation of a coupling device. The conventional resonator design
strategy within \gls{hfss} initially uses the eigenmode simulation setup
for the investigation of an unloaded design but then transfers that
design to a driven modal simulation setup for the design's modification
to accommodate the supplying of power. A \gls{pml} allows simulation of
an open face from which waves can radiate freely. The \gls{pml} boundary
is used to model the radiative losses that arise from an open
dissipative model with an attached transmission line. The \gls{pml}
boundary can quite easily be placed at the end of the waveguide for an
open model, no matter the relative design scheme. This enables the
investigations of unconventional waveguide orientation schemes that
still couple in power to the rectangular \gls{odnp} resonator while
preserving the necessary field orthogonalities. This relaxes the
restrictions of the driven modal setup.

\begin{figure*}
\centering
\includegraphics[width=6.5in,height=\textheight,keepaspectratio,alt={Sideviews
of electric (left column) and magnetic (right column) field magnitudes
of the TE011 mode for a cylindrical cavity design with coupling device
incorporated. The evanescent fields brought about by the iris port and
waveguide's introduction can be clearly seen. The difference between the
unperturbed TE011 mode fields without a probe included (top row) and the
areas perturbed by the helical probe's insertion (bottom row) can be
detected.}]{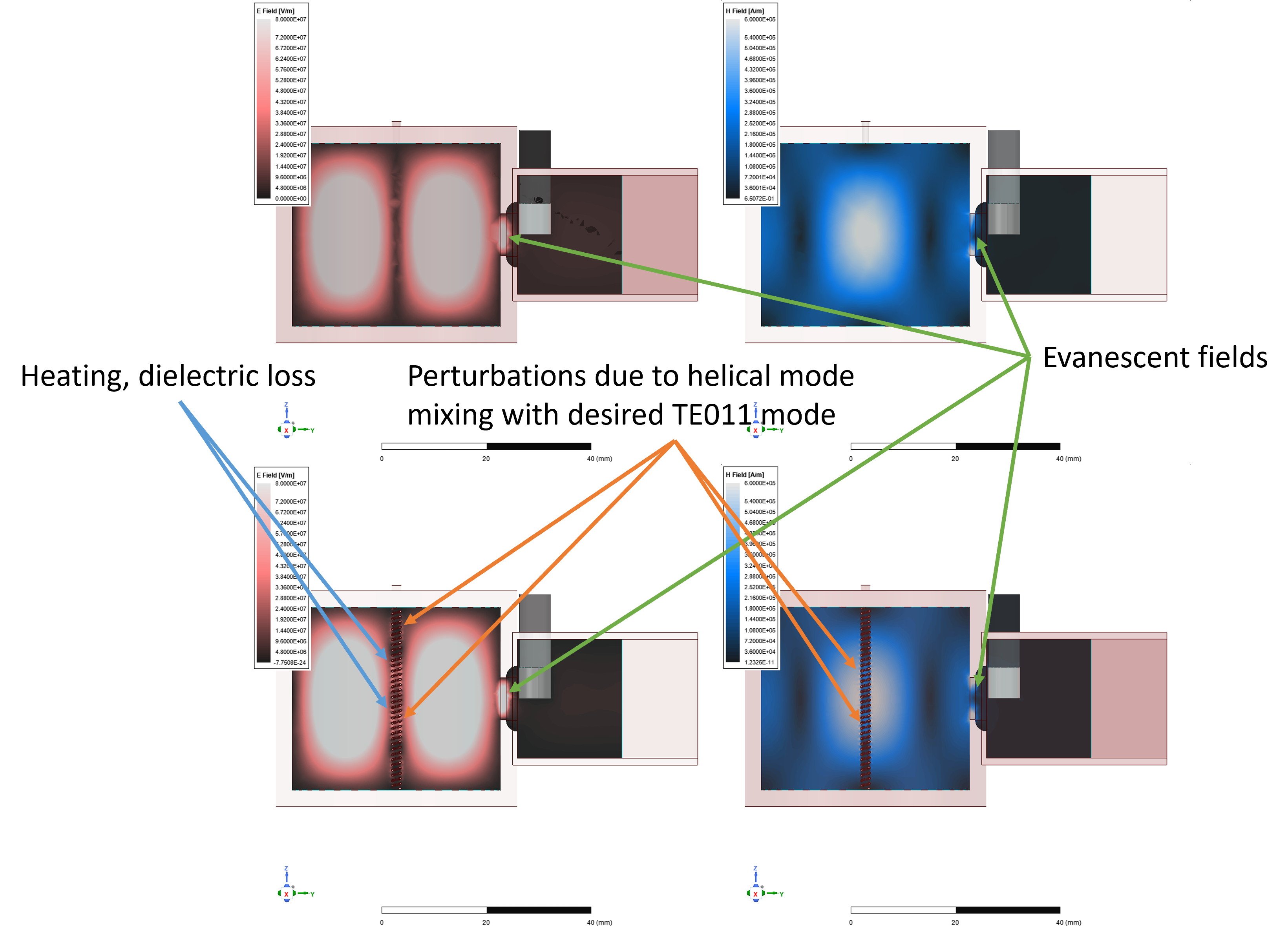}
\caption{Sideviews of electric (left column) and magnetic (right column)
field magnitudes of the TE\textsubscript{011} mode for a cylindrical
cavity design with coupling device incorporated. The evanescent fields
brought about by the iris port and waveguide's introduction can be
clearly seen. The difference between the unperturbed
TE\textsubscript{011} mode fields without a probe included (top row) and
the areas perturbed by the helical probe's insertion (bottom row) can be
detected.}\label{fig:CylCavWithSolenoid}
\end{figure*}

\emph{the third problem} is solved

by introducing a reciprocal approach to resonator design. To explain by
analogy, the classical trope of the opera singer shattering the wine
glass using solely their voice resembles a waveport simulation. The
opera singer relies on their extraordinary vocal capabilities to
modulate their pitch, direction, an internal resonances to match an
intrinsic resonances of the wine glass. In contrast, the strategy
employed here would be analogous to ringing the glass with a fork, and
employing a device that monitored pickup of that vibration in the vocal
folds of the singer. Though more technically involved, this would enable
the singer to optimize their vocal resonance without needing to activate
the vocal folds (optimizing the coupling device without modeling power
driven down the waveguide). Important here, it allows identification of
the intrinsic resonance of the glass before the singer (waveguide) even
interacts with it. Furthermore, as we shall see, such an eigenmode-based
strategy provides more useful information for situations that start with
a sub-optimal coupling to the power source.

The ability to view the evanescent fields inside of the waveguide for
any loaded design has shown to be incredibly useful for determining the
effects of individual coupling changes. Being able to zoom in and view
the fields within the resonator near the sample is also important for
visualizing how perturbations like the solenoid, coupling scheme, or an
adjustable coupling device can potentially introduce areas of high
electric field at or near the sample that we want to avoid as they lead
to potential sample heating and dielectric losses.

\subsection{Rapidly Screening Different Coupling
Devices}\label{sec:couplingBeta}

Forced to not use the traditional iris slit coupling schemes, we are
able to compare each alternative iris window for their abilities to best
couple with the resonator cavity without greatly disrupting the resonant
field of the desired TE\(_{102}\) mode. Within the eigenmode setup, the
ability to view the fields of the solved modes again comes in handy to
visualize the degree of disturbance either alternative coupling design
causes to the TE\(_{102}\) mode as well as how the transmission line
contains the fields reflected back into it and how devices like an iris
coupling screw can then be used to affect these evanescent fields.

This methodology enables a new avenue of resonator design, as we can
independently optimize the resonator's important attributes for
\gls{odnp} purposes (such as by adjusting the solenoid's pitch to deter
undesired hybridization between the main mode of the rectangular
resonator cavity and the degenerative modes surrounding the helix within
the cavity) as well as for practical purposes of achieving a critically
coupled design.

sec.~\ref{sec:orthoReqs} established the need for orthogonality between
the radio frequency \gls{nmr} excitation and the \gls{mw} frequency
\gls{esr} excitation. In particular, the longer dimension of the
rectangular cavity (which supports the two lobes of the microwave
electric field) must be perpendicular to both the \gls{rf} coil axis and
the microwave field direction. Furthermore, during \gls{odnp}, the
physics of the measurement demand that the static magnetic field
(\(B_0\)) that permits magnetic resonance be perpendicular to both the
\gls{rf} and the \gls{mw} field directions. Physically, the \(B_0\) is
typically generated side to side (when facing the instrument). Two
Helmholtz coils, encased in cooling plates, on either side generate the
static \(B_0\). In general, the spatial constraints of the gap between
these magnet plates demand that the waveguide attach to either the top
or back of the cavity. Traditional \gls{esr} TE\textsubscript{102} sets
permit the long dimension of the cavity to be oriented front to back
(keeping the vertical \gls{mw} field orthogonal to \(B_0\)); this
orientation permits the waveguide to couple to the cavity via a
capacitative iris slit. When the long dimension of the cavity must be
perpendicular to both \gls{rf} and microwave, it must be parallel to the
\(B_0\) field. Thus, the current design requires a device that allows
coupling into the cavity near the microwave magnetic field maximum. As
mentioned above, the investigation of a variety of non-traditional
coupling schemes is also enabled. We can evaluate many alternative
coupling schemes such that they maintain the required field
orthogonalities and still design a loaded resonator that fits within the
physical restrictions of our current instrumentation's magnet gap.

Fig.~\ref{fig:couplingDesigns} shows the four designs.
Tbl.~\ref{tbl:altCouplingLambdaCrit} lists their \(\Lambda_{crit}\)
values. Even though \(\beta\) (the coupling) for the different designs
ranges from 0.0335 (significantly undercoupled) to 248 (significantly
overcoupled), \(\Lambda_{critical}\) (eq.~\ref{eq:LambdaCrit}) only
ranges from 0.746 to 0.775. In other words, after adjustment of the
extent of the coupling (\emph{e.g.} by opening or constricting the iris
holes), all the coupling schemes explored would offer a similar field at
the sample given a fixed power incident from the waveguide. The
assumption that \(\Lambda_{critical}\) (eq.~\ref{eq:LambdaCrit}) remains
fixed for a particular design choice excellently predicts how the actual
\(\Lambda\) (eq.~\ref{eq:Lambda}) scales with coupling. For example, an
adjustment of the size of the metal partition in the symmetrical
inductive design (changing the size of the opening on either side)
changes \(\beta\) from 0.109 to 4.32, but \(\Lambda_{critical}\) remains
fixed to \(0.753\pm0.004\) (sec.~\ref{sec:SILambdaCritOpening}).

\begin{table*}
\caption{Uncoupled (\(Q_u\)) and coupled (\(Q_c\)) quality factors, coupling (\(\beta\)), \(\Lambda\), and \(\Lambda_{critical}\) for the alternative coupling schemes, without an iris screw.}
\label{tbl:altCouplingLambdaCrit}
\begin{ruledtabular}
\begin{tabular}{lllrrrrr}
Coupling scheme & Design & Field plots & \(Q_u\) & \(Q_c\) & \(\beta\) & \(\Lambda\) & \(\Lambda_{critical}\) \\
\hline
Symmetrical capacitive & fig.~\ref{fig:couplingDesigns}(a) & fig.~\ref{fig:diffFigSymCap} & \(1.29\times10^{4}\) & 51.9 & 248 & 0.0695 & 0.775 \\
Resonant & fig.~\ref{fig:couplingDesigns}(b) & fig.~\ref{fig:diffFigResonant} & \(1.29\times10^{4}\) & 60.8 & 211 & 0.0746 & 0.769 \\
Grated symmetrical inductive & fig.~\ref{fig:couplingDesigns}(c) & fig.~\ref{fig:diffFigGratSymInd} & \(1.29\times10^{4}\) & \(1.25\times10^{4}\) & 0.0335 & 1.04 & 0.746 \\
Symmetrical inductive & fig.~\ref{fig:couplingDesigns}(d) & fig.~\ref{fig:diffFigSymInd} & \(1.29\times10^{4}\) & \(7.50\times10^{3}\) & 0.721 & 0.808 & 0.750 \\
\end{tabular}
\end{ruledtabular}
\end{table*}

\begin{figure}
\centering
\includegraphics[width=3.25in,height=\textheight,keepaspectratio,alt={Top
views of four coupling schemes for the rectangular resonator with a
solenoidal probe. (a) Symmetrical capacitive. (b) Resonant. (c) Grated
symmetrical inductive. (d) Symmetrical
inductive.}]{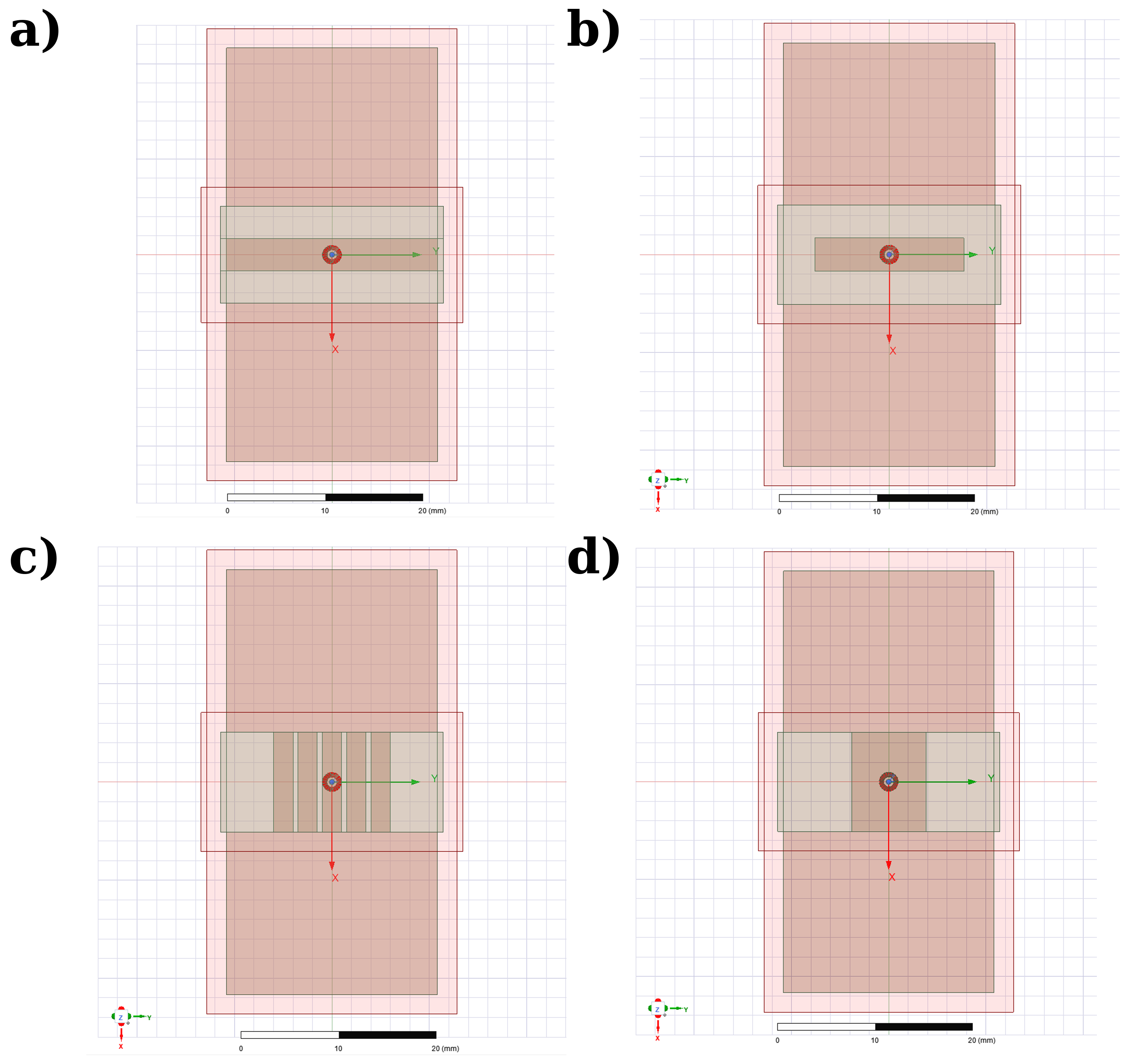}
\caption{Top views of four coupling schemes for the rectangular
resonator with a solenoidal probe. \textbf{(a)} Symmetrical capacitive.
\textbf{(b)} Resonant. \textbf{(c)} Grated symmetrical inductive.
\textbf{(d)} Symmetrical inductive.}\label{fig:couplingDesigns}
\end{figure}

\subsection{Return to Parametric Eigenmode
Maps}\label{return-to-parametric-eigenmode-maps}

By remaining within eigenmode, we can both detect multiple modes,
including the silent modes, which accept almost no power through
whichever coupling scheme is being used. While the driven modal
simulation setup enables the investigation of a loaded resonator design,
it does relinquish the ability to view all resonant modes solved along
the simulation's frequency range and easily view the fields of all those
modes. The driven modal simulation setup also requires some knowledge of
acceptable coupling designs to utilize to acquire any meaningful results
from the simulated frequency sweep of the designed device. This can
force the designer to fall back into using more traditional
investigation methods of supplying power to a resonator.

\begin{figure}
\centering
\includegraphics[width=3.25in,height=\textheight,keepaspectratio,alt={Map
of modes identical to fig.~ (including the same color scheme, etc.) but
for a design that includes an inductive iris and a waveguide terminated
in a PML. The new (red) mode near 9.66~GHz corresponds to a standing
wave inside the waveguide (hence its very low Q-factor), and is not of
interest. As discussed in the text, several modes change in both
frequency and Q-factor upon addition of the coupling device and
transmission line.}]{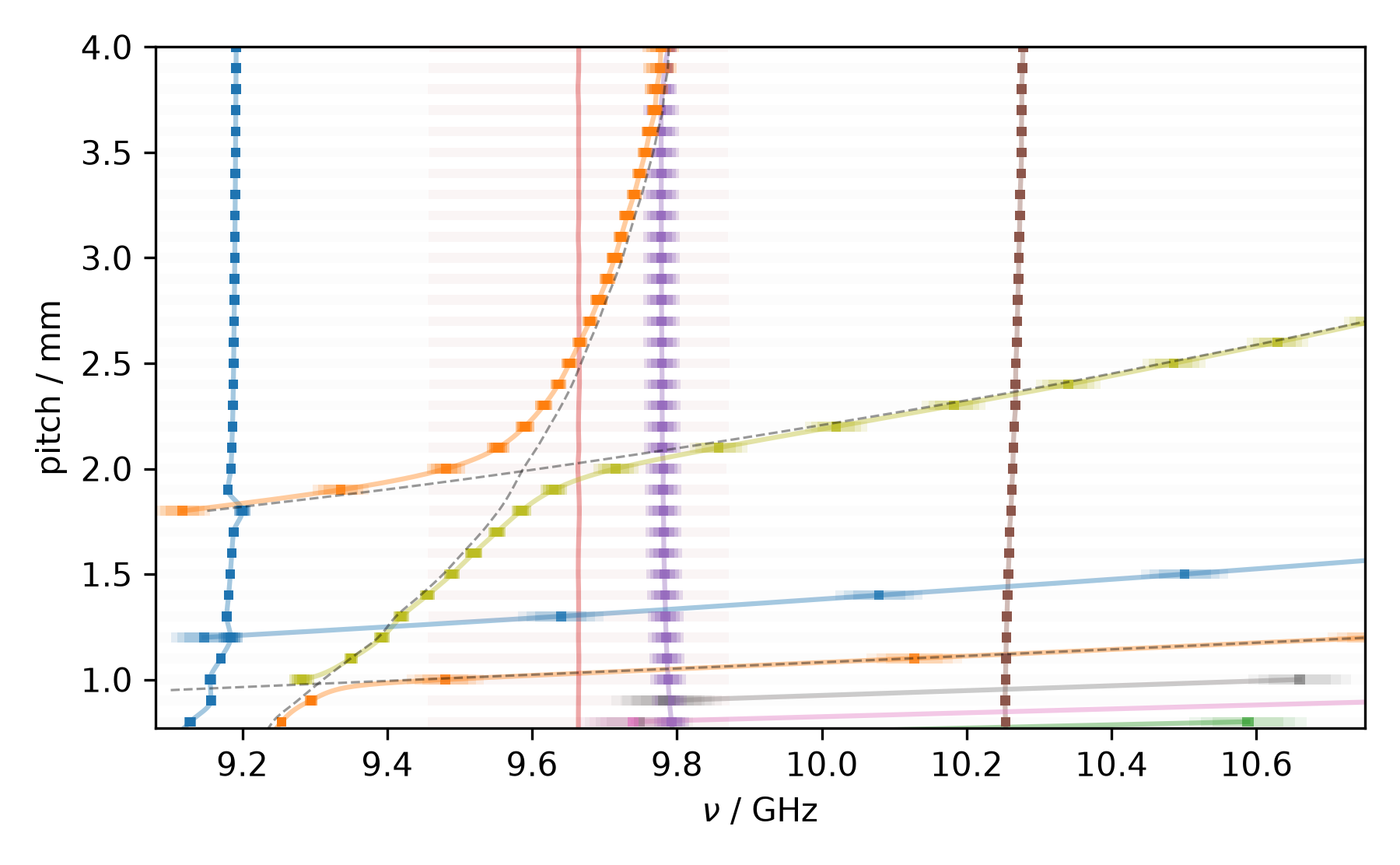}
\caption{Map of modes identical to
fig.~\ref{fig:MappingModesByFreqvPitchUncoupled} (including the same
color scheme, \emph{etc.}) but for a design that includes an inductive
iris and a waveguide terminated in a \gls{pml}. The new (red) mode near
9.66~GHz corresponds to a standing wave inside the waveguide (hence its
very low \(Q\)-factor), and is not of interest. As discussed in the
text, several modes change in both frequency and \(Q\)-factor upon
addition of the coupling device and transmission
line.}\label{fig:MappingModesByFreqvPitchCoupled}
\end{figure}

In the coupled mode map fig.~\ref{fig:MappingModesByFreqvPitchCoupled}
(compared with the uncoupled map in
fig.~\ref{fig:MappingModesByFreqvPitchUncoupled}), the
TM\textsubscript{111} mode shifts substantially in frequency. This shift
significantly alters the distance relative to the TE\textsubscript{102}
mode. This shift arises from opening the cavity to the waveguide and
allowing current to run across the metallic bridge of the inductive
iris. This current generates an evanescent magnetic field that extends
into the cavity. Just as excluding regions that store magnetic energy
raises the resonance frequency (eq.~\ref{eq:slater}), adding such a
region lowers the frequency. It's also noteworthy that between the
uncoupled and coupled investigations, the TE\textsubscript{111} and
TE\textsubscript{112} appear to have a much less significant change in
their resonance frequencies while the TE021 mode appears at a lower
resonance frequency in the coupled designs vs the uncoupled. None of the
\gls{te} modes show any dependence on their resonance frequencies
relative to the solenoid's pitch.

\begin{figure}
\centering
\includegraphics[width=3.25in,height=\textheight,keepaspectratio,alt={Mode
map predicting fraction of total power coupled into the cavity at
different frequencies (units of 1/\textbackslash text\{Hz\}), from 9.45
to 10~GHz frequency and 0.9 to 3~mm
pitch.}]{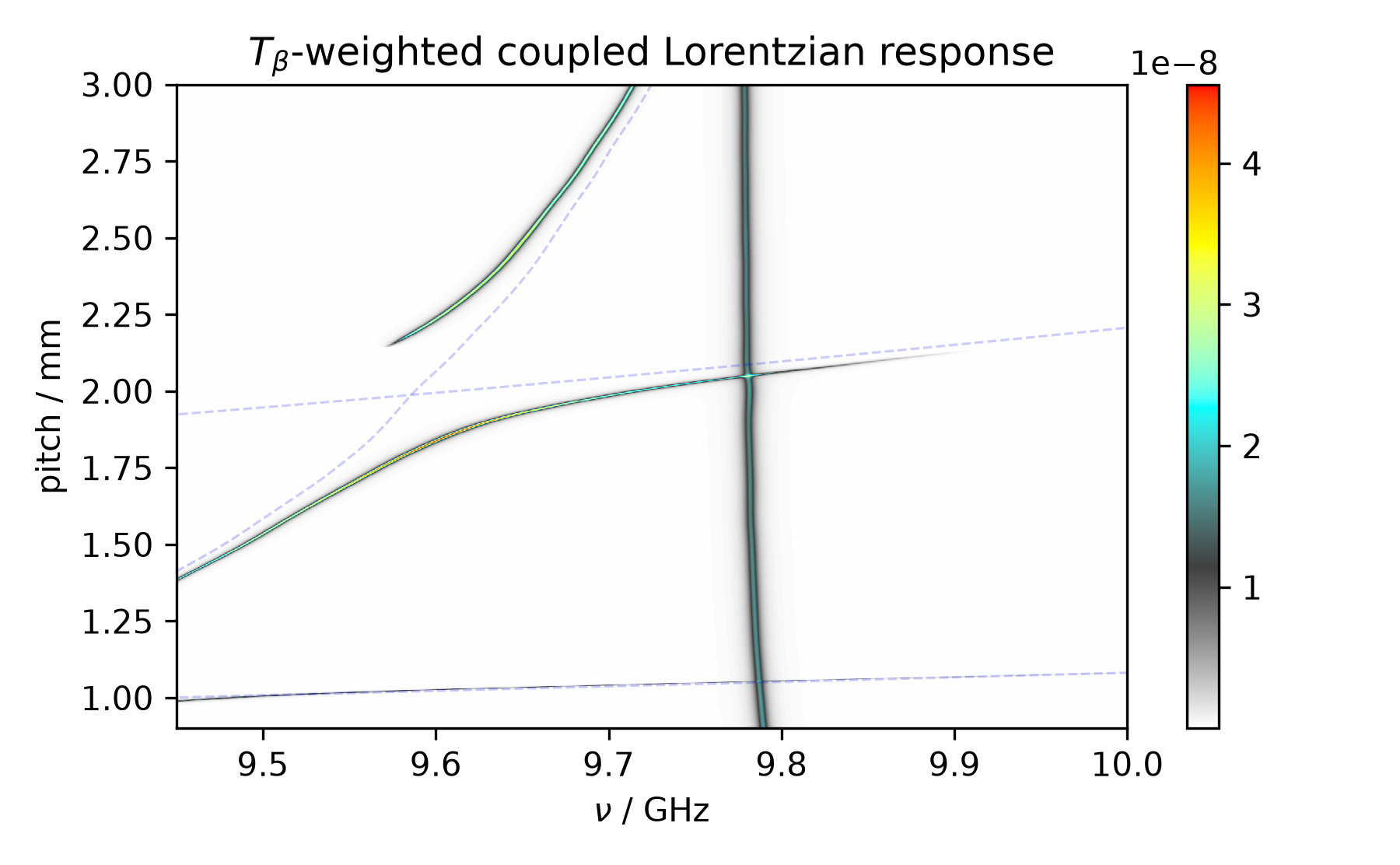}
\caption[Mode map predicting fraction of total power coupled into the
cavity at different frequencies]{\textbf{Mode map predicting fraction of
total power coupled into the cavity at different frequencies} (units of
\(1/\text{Hz}\)), from 9.45 to 10~GHz frequency and 0.9 to 3~mm
pitch.}\label{fig:MappingModesByFreqvPitchUncoupledLorentzian}
\end{figure}

The \(Q\) factor of the coupled resonator determines (via
eq.~\ref{eq:Qfreqrelat}) the width of the resonances in
fig.~\ref{fig:MappingModesByFreqvPitchUncoupledLorentzian}, while the
value of \(T_\beta\) (eq.~\ref{eq:PowerTransferBeta}) determines the
integrated amplitude of the Lorentzians.

However, with the addition of opening the cavity resonator for the
transmission of power, perturbations where modes appear to overlap
appear more hybridized in their interactions. These can be seen by the
TM\(_{111}\) mode's interactions with the TE111 mode and 3 lobed helix
mode as the solenoid's pitch increases to a 2.0 mm height and larger.
The hybridization of the TE\textsubscript{102} mode and 3 lobed helix
mode cross each other over a short range of solenoid pitches while the
TM\textsubscript{111} mode does not appear to separate from the
TE\textsubscript{102} mode once they cross paths, elucidating each of
these two perturbing modes' interactions with the TE\textsubscript{102}
mode independently.

By looking at the effect of changing the solenoid's pitch for the
coupled designs, most modes are minimally affected at pitches where
their resonance frequencies are separated from other nearby modes. The
helix modes in general appear to most strongly affect the TE102 mode
directly where they overlap, but this doesn't extend much further as
long as there is a notable difference in their resonance frequencies.
The same cannot be said for the helix modes (at least the 3 lobed helix
mode) and the TM\(_{111}\) mode which shows an area of perturbation both
in terms of varying the helix's pitch and causing noticeable variation
in each of their resonance frequencies.

The resonator efficiency parameter, \(\Lambda\), serves as a useful
indicator of a resonator's magnetic field strength (over a specified
volume) relative to the resonator's power loss. Because this is relative
to power loss, it's extremely useful to determine this parameter for a
loaded/coupled design. Using eq.~\ref{eq:Lambda}, we take advantage of
the field expression calculator tool within the \gls{hfss} eigenmode
simulation setup to determine this parameter over the intended volume of
the sample cylinder, determining the resonator's relative magnetic field
strength that aligns within the region of the solenoid probe.

\subsection{Understanding and Optimizing a Device to Vary
Coupling}\label{understanding-and-optimizing-a-device-to-vary-coupling}

As a function of the iris screw position \(x\) (the distance from the
partition to the bottom of the screw), the coupling in
fig.~\ref{fig:BetavsIrisScrewHeight} fits well to a train of equally
spaced Lorentzians: \[\beta(x)=\beta_{min}
+\sum_{n=0}^{4}
\frac{\beta_{max}}
{1+\left(\frac{2(x-x_0-n\Delta x)}{w}\right)^2}\] where \(x_0\) is the
position of the first peak (just beyond the left edge of the plot),
\(\Delta x\) is the spacing between peaks, \(w\) is the full width at
half maximum of the Lorentzians, \(\beta_{max}\) is the peak height
above the baseline, and \(\beta_{min}\) is the baseline. The fit gives
\(x_0=-0.017\lambda_g\), \(\Delta x=0.502\lambda_g\),
\(w=0.045\lambda_g\), \(\beta_{max}=7.55\), and \(\beta_{min}=0.042\).
Here, \(\lambda_g\) is the guide wavelength (the distance between planes
of equal phase along the waveguide), which, for the TE\textsubscript{10}
mode of a rectangular waveguide, is \citep{Pozar2012GuideWavelength}
\[\lambda_g=\frac{\lambda}{\sqrt{1-(\nu_c/\nu)^2}}\] where
\(\lambda=c/\nu\) is the free-space wavelength, and \(\nu_c=c/2a\) is
the cutoff frequency, set by the larger width \(a\) of the waveguide
opening. For a WR-90 waveguide (\(a=22.86\)~mm, \(\nu_c=6.557\)~GHz) at
9.80~GHz, \(\lambda_g=41.16\)~mm.

\begin{figure}
\centering
\includegraphics[width=3.25in,height=\textheight,keepaspectratio,alt={A
set of parametric simulations models how a copper screw at different
distances from the iris modulates the coupling (\textbackslash beta) of
the symmetrically inductive coupled design. Markers give \textbackslash
beta from the HFSS simulations (copper iris screw); the line is the fit
to a train of Lorentzians described in the
text.}]{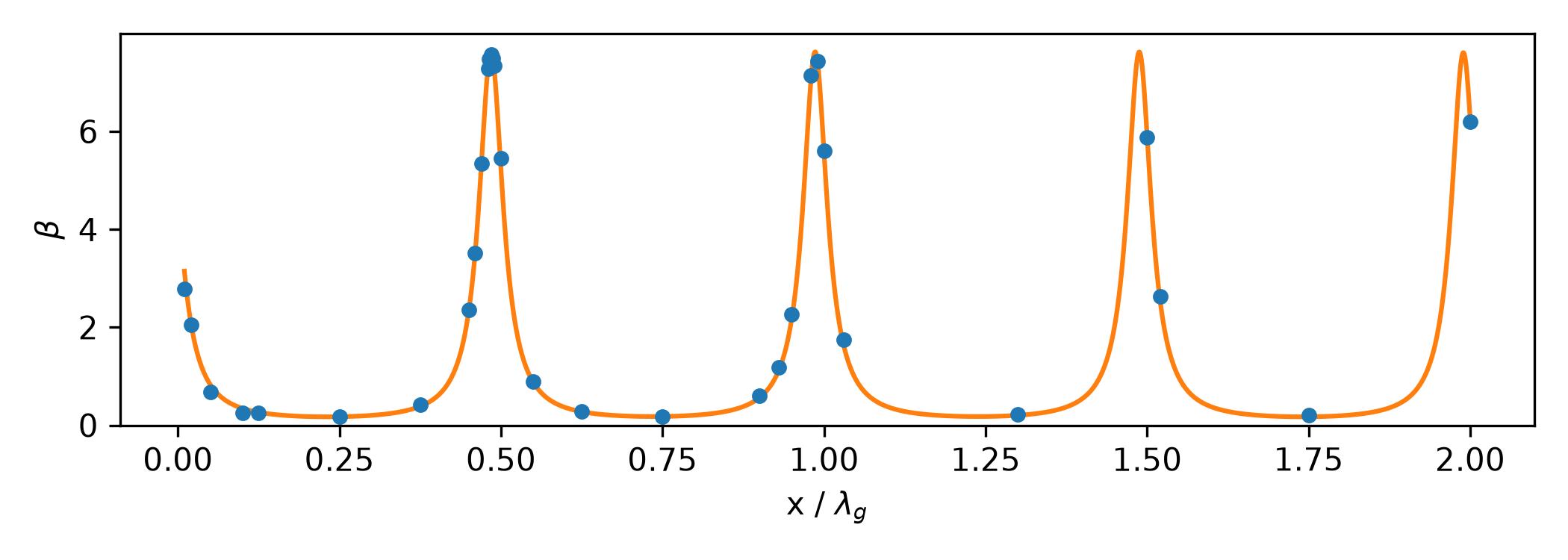}
\caption[A set of parametric simulations models how a copper screw at
different distances from the iris modulates the coupling (\(\beta\)) of
the symmetrically inductive coupled design.]{\textbf{A set of parametric
simulations models how a copper screw at different distances from the
iris modulates the coupling (\(\beta\)) of the symmetrically inductive
coupled design.} Markers give \(\beta\) from the \gls{hfss} simulations
(copper iris screw); the line is the fit to a train of Lorentzians
described in the text.}\label{fig:BetavsIrisScrewHeight}
\end{figure}

\begin{figure}
\centering
\includegraphics[width=3.25in,height=\textheight,keepaspectratio,alt={Schematic
of iris screw incorporated model based on relative fractional guide
wavelength distance from the coupling
port}]{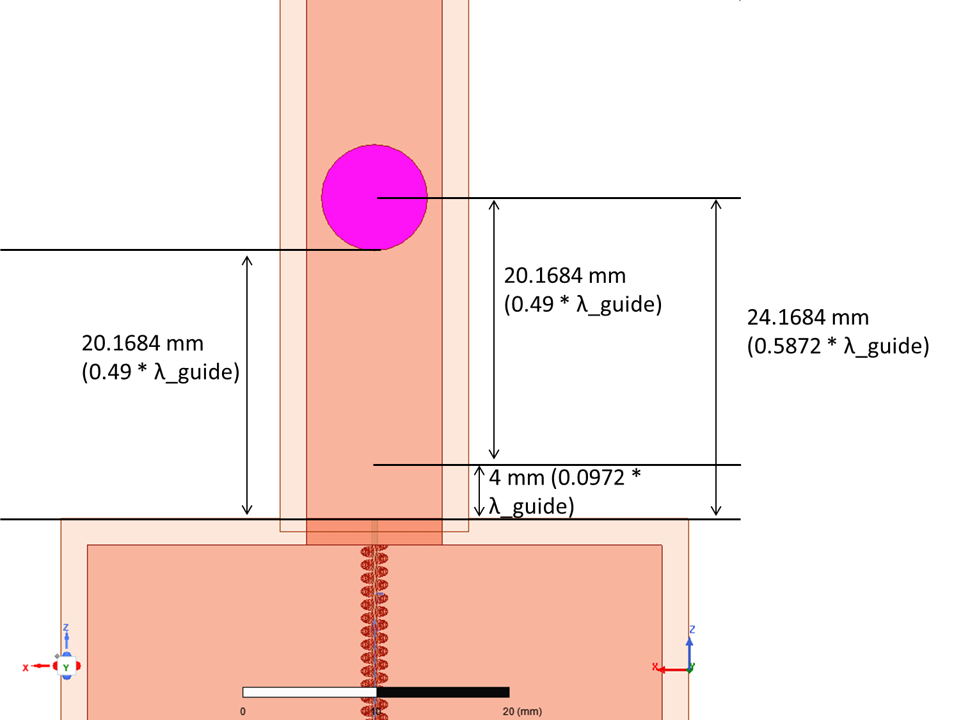}
\caption{Schematic of iris screw incorporated model based on relative
fractional guide wavelength distance from the coupling
port}\label{fig:IrisScrewHeight}
\end{figure}

\begin{figure}
\centering
\includegraphics[width=3.25in,height=\textheight,keepaspectratio,alt={Side
view of the electric field magnitude of the overall proposed ODNP
resonator design. The design includes a solenoidal probe, a symmetric
inductive coupling scheme, and an iris screw. See fig.~ for the magnetic
field.}]{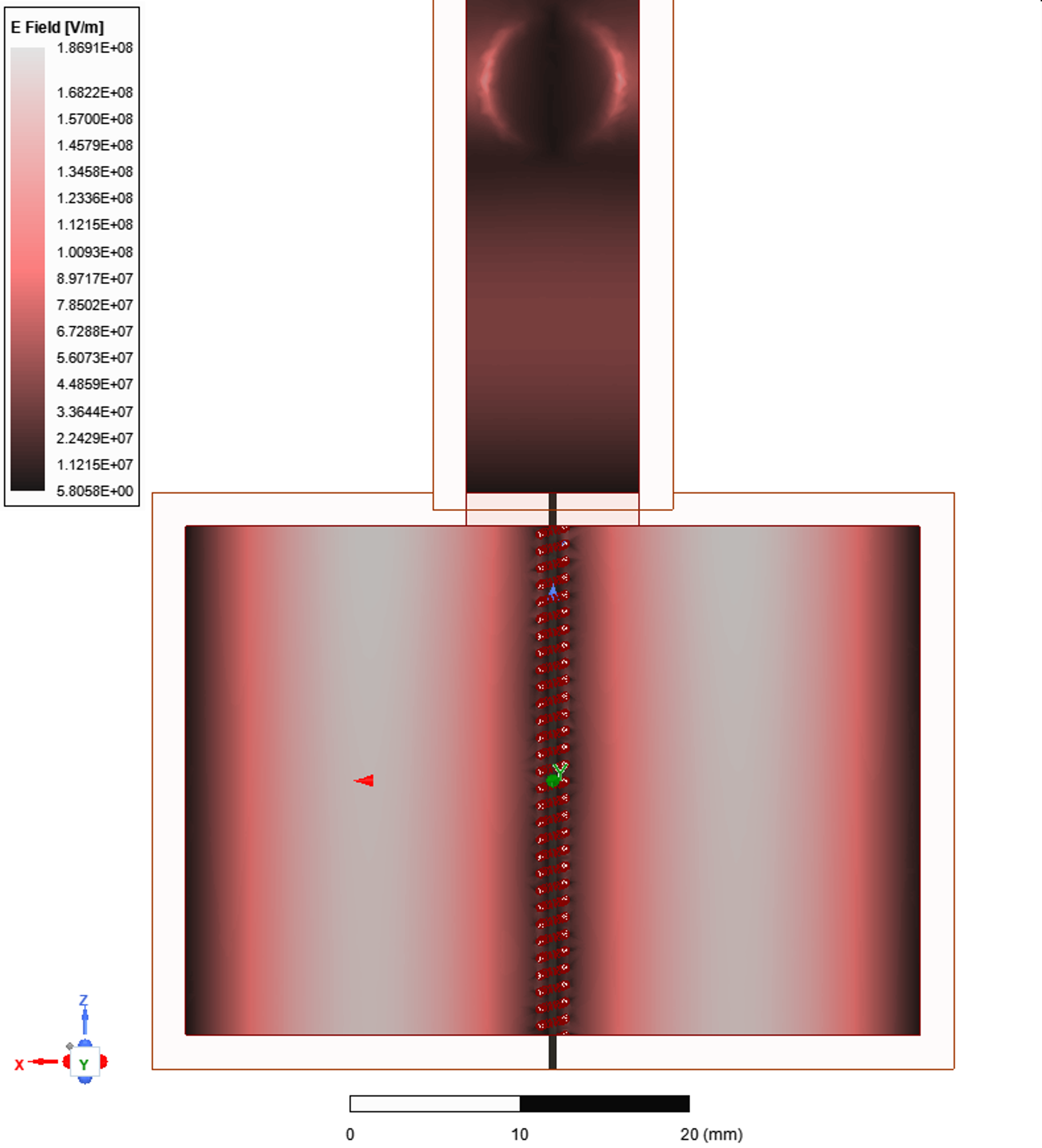}
\caption{Side view of the electric field magnitude of the overall
proposed \gls{odnp} resonator design. The design includes a solenoidal
probe, a symmetric inductive coupling scheme, and an iris screw. See
fig.~\ref{fig:IrisScrewSideviewH} for the magnetic
field.}\label{fig:IrisScrewSideview}
\end{figure}

\begin{figure}[b]
\centering
\includegraphics[width=3.25in,height=\textheight,keepaspectratio,alt={Magnetic
field magnitude concomitant with the electric field in
fig.~.}]{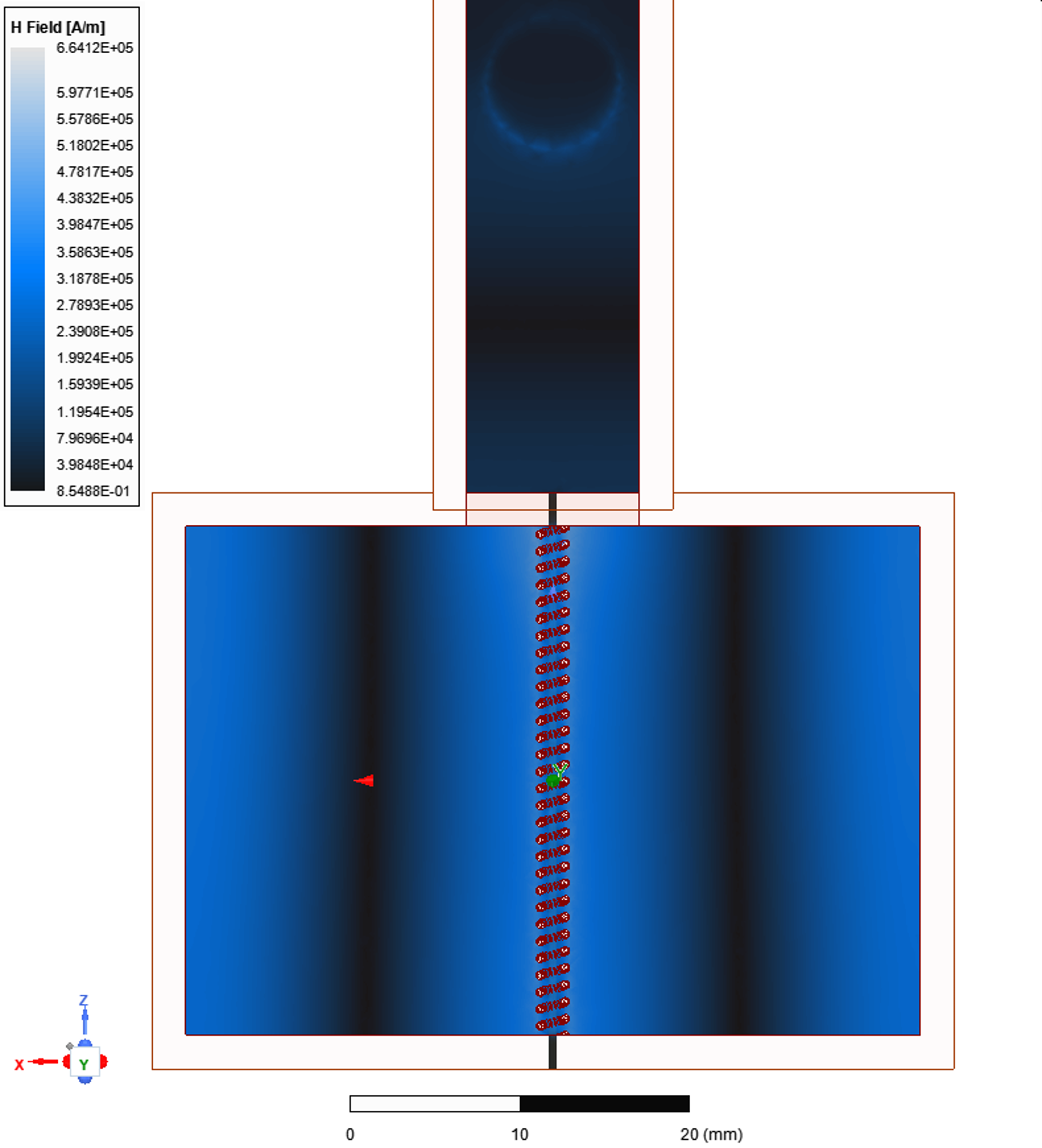}
\caption{Magnetic field magnitude concomitant with the electric field in
fig.~\ref{fig:IrisScrewSideview}.}\label{fig:IrisScrewSideviewH}
\end{figure}

\subsection{Returning to Traditional Waveport
Simulations}\label{returning-to-traditional-waveport-simulations}

\begin{figure}
\centering
\includegraphics[width=3.25in,height=\textheight,keepaspectratio,alt={S\_\{11\}
from the waveport simulation of a TE102 resonator with integrated 1~mm
pitch solenoid (inductively coupled). The Q-factor of this design based
on the FWHM of the simulated reflection plot above is determined to be
7530, in agreement with the simulated Q for this design in the eigenmode
setup (7416). In modeling this design both in the eigenmode and waveport
simulation setups the iris screw placed in the waveguide for the fine
adjustment of coupling was fully pulled out to be flush with the inner
face of the waveguide and matches the expectation of being slightly
undercoupled.}]{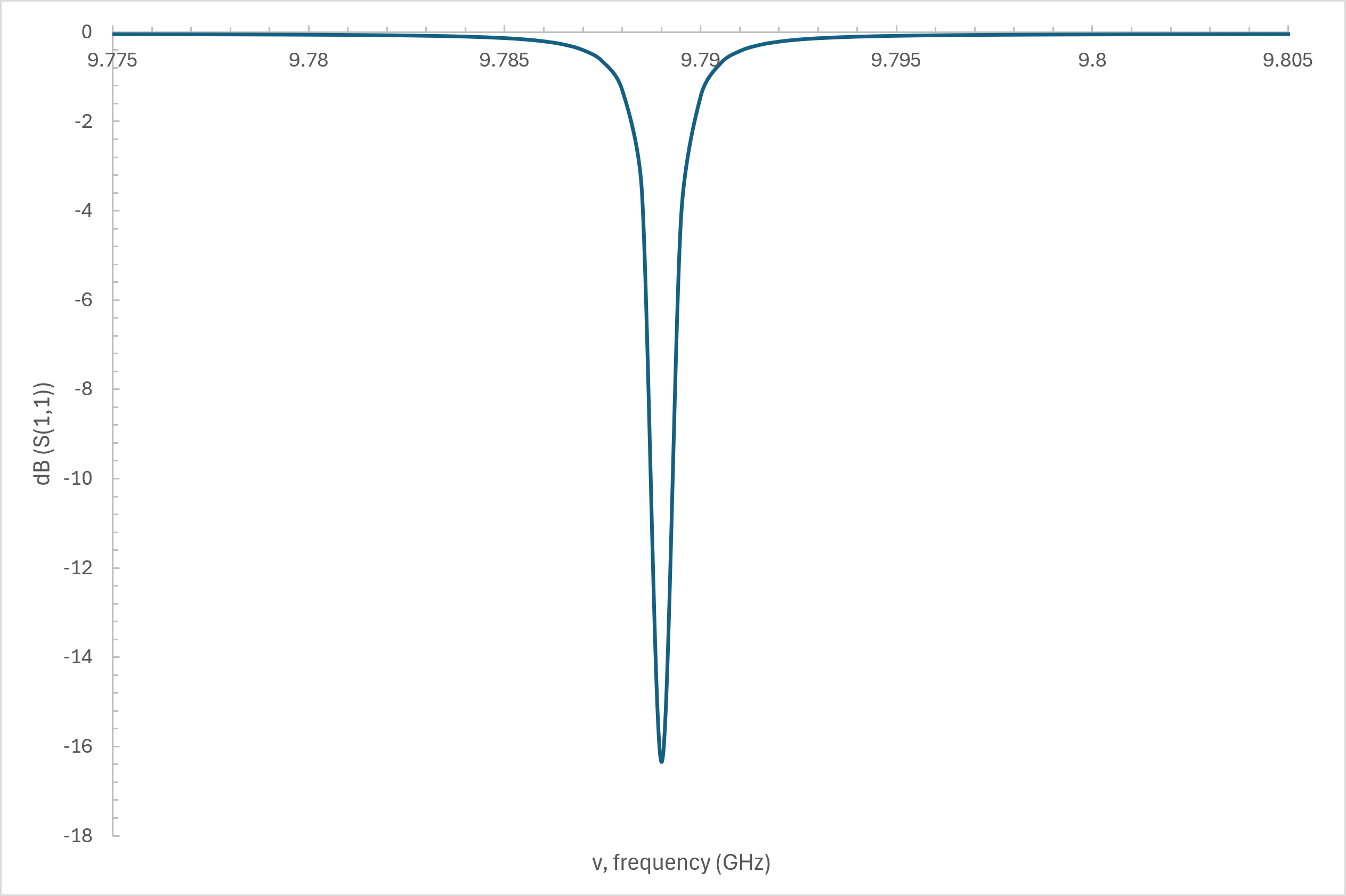}
\caption[\(S_{11}\) from the waveport simulation of a
TE\textsubscript{102} resonator with integrated 1~mm pitch solenoid
(inductively coupled).]{\textbf{\(S_{11}\) from the waveport simulation
of a TE\textsubscript{102} resonator with integrated 1~mm pitch solenoid
(inductively coupled).} The \(Q\)-factor of this design based on the
\gls{fwhm} of the simulated reflection plot above is determined to be
7530, in agreement with the simulated Q for this design in the eigenmode
setup (7416). In modeling this design both in the eigenmode and waveport
simulation setups the iris screw placed in the waveguide for the fine
adjustment of coupling was fully pulled out to be flush with the inner
face of the waveguide and matches the expectation of being slightly
undercoupled.}\label{fig:S11fromWaveport_1mmpitch_pegout}
\end{figure}

After completion of an adjustable, near critically matched coupling
design, the transition to traditional waveport simulations with
\(S_{1,1}\) predictions becomes straightforward. Specifically, a modal
waveport replaces the \gls{pml} in the same position, with the resulting
\(S_{1,1}(\nu)\) shown in
fig.~\ref{fig:S11fromWaveport_1mmpitch_pegout}.

Traditional methods are done through transferring the active design to a
Driven Modal design setup, where often a conventional coupling approach
such as an iris port with waveguide approach is employed. This is done
in the Driven Modal setup to enable the easy interpretation of the
active coupled mode, including its resonator efficiency and reflection
coefficient parameters.

This is very useful as the typical purpose of the waveport simulation is
to collect a simulated frequency-dependent reflection coefficient
(\(S_{1,1}(\nu)\)) that predicts the results that would be seen for a
physical device using a vector network analyzer measurement.

\section{Conclusion}\label{conclusion}

Eigenmode simulations explore the mathematical structure of a microwave
resonator design in a way that waveport simulations cannot. This
strength benefits not only the design of the resonator itself, but --
somewhat surprisingly -- also the ability to couple the resonator to a
waveguide or other transmission line.

In practical terms, eigenmode simulations easily focus on a mode of
interest, with no need for the designer to consider coupling to the
transmission line or to know the precise frequency before simulating;
however, their ability to surveil all eigenmodes of a designed structure
proves more powerful. In particular, simply choosing design parameters
so that a desired mode remains far in frequency from other eigenmodes
with less desirable properties leads to an optimized design.
Furthermore, exploring an eigenmode map as a function of a design
parameter reveals avoided mode crossings. Avoided mode crossings help to
highlight (and avoid) modes that couple particularly strongly to a
desired mode, leading to the most deleterious effects on the design.
Here, the strategy of generating such parametric mode maps and choosing
design parameters to isolate the desired mode from other modes provides
not just a single example of a solenoid integrated into a rectangular
\gls{te} mode cavity, but a map for constructing such devices in
general. This provides a roadmap for a series of devices capable of both
efficient saturation of \gls{esr} transitions and efficient detection of
\gls{nmr}.

The utility of eigenmode simulations does not end with the design of the
resonator itself, however, but offers guidance on how to design
effective and adjustable coupling to a waveguide or other transmission
line. A \gls{pml} (or ostensibly any other model of impedance-matched
line termination) models the radiative losses of the resonator into the
transmission line, which decades-old theory quantitatively links to a
numerical prediction of the level of over- \emph{vs.} critical
\emph{vs.} under- coupling. Eigenmode simulations with an embedded
\gls{pml} allow the designer to explore and optimize a wide range of
coupling schemes without having to first know how they will couple to a
mode of interest. Here, they point to the They also highlight how
addition of the coupling device inevitably shifts the parametric
eigenmode map, allowing the desired resonator performance to carry over
into the coupled design. Here, they guide the selection of an
inductively top-coupled waveguide with a copper screw approximately
\(\lambda_g/2\) from the coupling iris.

Having laid out a unique design strategy, this work provides a strong
motivation for building and testing the optimized resonator design,

as well as testing the implication that choosing an optimal position in
the mode map leads to reduced responsiveness to machining imperfections.
Finally, parallel implementation will be obvious to those familiar with
other \gls{fem} simulation tools (in particular the open-source Palace
tool). This general strategy has potentially broad applications to
anyone designing an \gls{rf} and/or \gls{mw} resonant device (including
those for \gls{esr} and/or \gls{nmr} applications), especially those who
cannot resort to the conventional/traditional design tropes used
throughout the existing literature pertaining to whichever kind of
device they are actively investigating.

%% file: supplement-body.tex
\begin{figure*}
\centering
\includegraphics[width=6.5in,height=\textheight,keepaspectratio,alt={Initial
version of Uncoupled Mode map with detected modes
identified}]{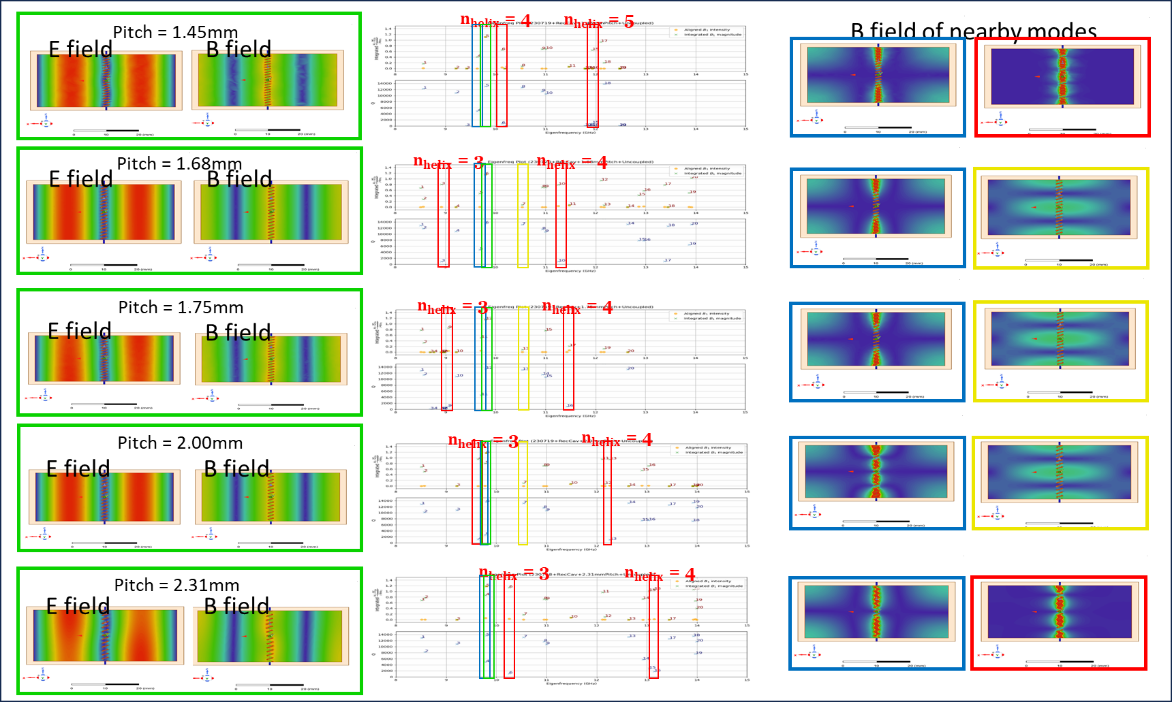}
\caption{Initial version of Uncoupled Mode map with detected modes
identified}\label{fig:needsname3}
\end{figure*}

\section{\texorpdfstring{\(\Lambda_{critical}\) versus iris opening
size}{\textbackslash Lambda\_\{critical\} versus iris opening size}}\label{sec:SILambdaCritOpening}

Tbl.~\ref{tbl:openingLambdaCrit} lists the eigenmode results for the
symmetrical inductive coupling design as the width of the metallic
partition in the iris (or, for a grated partition, the width of the
gaps) is varied. While \(\beta\) varies from 0.109 to 4.32,
\(\Lambda_{critical}\) (eq.~\ref{eq:LambdaCrit}) remains between 0.749
and 0.757.

\begin{table*}
\caption{Coupled quality factor (\(Q_c\)), coupling (\(\beta\)), \(\Lambda\), and \(\Lambda_{critical}\) for the symmetrical inductive design as the size of the iris opening is varied, via the width of a solid partition or the gaps of a grated partition; \(Q_u=1.29\times10^{4}\) throughout. The 5 mm simulation was not fully converged.}
\label{tbl:openingLambdaCrit}
\begin{ruledtabular}
\begin{tabular}{llrrrr}
Partition & Width or gap & \(Q_c\) & \(\beta\) & \(\Lambda\) & \(\Lambda_{critical}\) \\
\hline
Solid & 5 mm wide & \(2.43\times10^{3}\) & 4.32 & 0.464 & 0.757 \\
Solid & 7 mm wide & \(6.00\times10^{3}\) & 1.15 & 0.726 & 0.753 \\
Solid & 7.63 mm wide & \(7.34\times10^{3}\) & 0.759 & 0.802 & 0.752 \\
Solid & 8 mm wide & \(8.25\times10^{3}\) & 0.565 & 0.849 & 0.751 \\
Solid & 10 mm wide & \(1.15\times10^{4}\) & 0.123 & 1.00 & 0.749 \\
2 mm, 3 grates & 1 mm gaps & \(8.17\times10^{3}\) & 0.580 & 0.849 & 0.755 \\
2 mm, 3 grates & 2 mm gaps & \(1.11\times10^{4}\) & 0.162 & 0.984 & 0.750 \\
2 mm, 3 grates & 3 mm gaps & \(1.16\times10^{4}\) & 0.109 & 1.01 & 0.753 \\
\end{tabular}
\end{ruledtabular}
\end{table*}

\section{RLC models}\label{rlc-models}

\ifglsused{rlc}{An}{A} \gls{rlc} equivalent resonant circuit is often
used as the model for a basic \gls{mw} resonator. Although we will not
delve extensively into this analogy, the total input power delivered to
the resonator, \(P_{input}\), can be defined in terms of the power loss,
resonance frequency, and average magnetic (\(W_{m}\)) and average
electric (\(W_{e}\)) energies stored in the analogous circuit's
respective inductor and capacitor as shown below.

\[P_{input} = P_{loss} + 4 j \pi \nu_{0} (W_{m} -
W_{e})\] \citep{Pozar2012MicEng}

While the energies stored in the \gls{mw} cavity oscillate between
inductive and capacitive, the fields of the transverse mode generated at
the respective resonance frequency being studied also depend on how
those energies are stored (including at what phase). The magnetic and
electric energies each conversely alternate between maxima equal to
twice their average energies and nulls in quadrature with each other. At
resonance, where \(W_{m}\) and \(W_{e}\) are equivalent, the resonator's
input impedance is purely resistive and real. This helps illustrate Q's
ability to serve as a measure of the resonator's dissipative losses as
these losses are represented through the cumulative resistance of the
equivalent resonant circuit.

\[Q_{u} = 2 \pi \nu_{0} (\frac{W_{m} + W_{e}}{P_{loss}}) = \frac{1}{2 \pi
\nu_{0} R C}\]

During traditional investigations in cavity resonator design, major
attention when designing a closed cavity resonator gets paid to
maintaining a maximum of the resonator's quality factor. When
incorporating the inclusion of a coupling device, sustaining a maximum Q
is imperative along with minimally perturbing that design (and minimally
disrupting said achievable Q). A method for supplying power to a
resonator includes the incorporation of a transmission line with a
coaxial line or waveguide in some form into the resonator's design,
electromagnetically ``opening'' the model and allowing the entrance and
emanation of electromagnetic energy.

Returning to the series \gls{rlc} circuit analogy, this device
modification for the supply of power into a cavity resonator serves to
behave the same as an externally applied resistive load. This external
load represents the energy lost by the now electromagnetically
``opened'' cavity resonator through the coupling holes used to
incorporate the supplying of power to the designed device.

\section{\texorpdfstring{Imaginary
\(\mathbf{J}^t\)}{Imaginary \textbackslash mathbf\{J\}\^{}t}}\label{sec:SIimagJt}

A good conductor (\(\sigma\gg\omega\epsilon\)) has a complex propagation
constant \citep{Pozar2012ConductorFields}:
\begin{equation}\protect\phantomsection\label{eq:PropConstGamma}{\gamma=\frac{1+i}{\delta}}\end{equation}
where \(\delta=\sqrt{2/\omega\mu\sigma}\) is the skin depth. This,
together with its intrinsic impedance \citep{Pozar2012ConductorFields}:
\begin{equation}\protect\phantomsection\label{eq:surfaceImpedance}{Z_s=(1+i)\sqrt{\frac{\omega\mu}{2\sigma}},}\end{equation}
determines the relationship between the strength of the tangential
electric field component along a direction (\(x\)) normal to the
surface,
\begin{equation}\protect\phantomsection\label{eq:conductorElectricField}{E_\parallel(x)=Z_s H_0 e^{-\gamma x},}\end{equation}
and the strength (\(H_0\)) of the tangential magnetic field (which is
perpendicular to both \(x\) and \(E_\parallel\)). At the surface,
\(E_\parallel(0)=Z_sH_0\) has equal in-phase and quadrature components,
with both inversely proportional to \(\sqrt{\sigma}\), and therefore
vanishing for a perfect conductor.

\section{Residual fields for coupling
schemes}\label{residual-fields-for-coupling-schemes}

The following field plots show the residual magnetic field near the
solenoidal probe for each coupling scheme explored in
fig.~\ref{fig:couplingDesigns}. The upper panels give the real and
imaginary parts of the Cartesian components. The lower panel gives the
magnitude of the complex residual field vector.

\begin{figure*}
\centering
\includegraphics[width=5.5in,height=\textheight,keepaspectratio,alt={Residual
magnetic field for the symmetrical capacitive coupling scheme
(fig.~(a)).}]{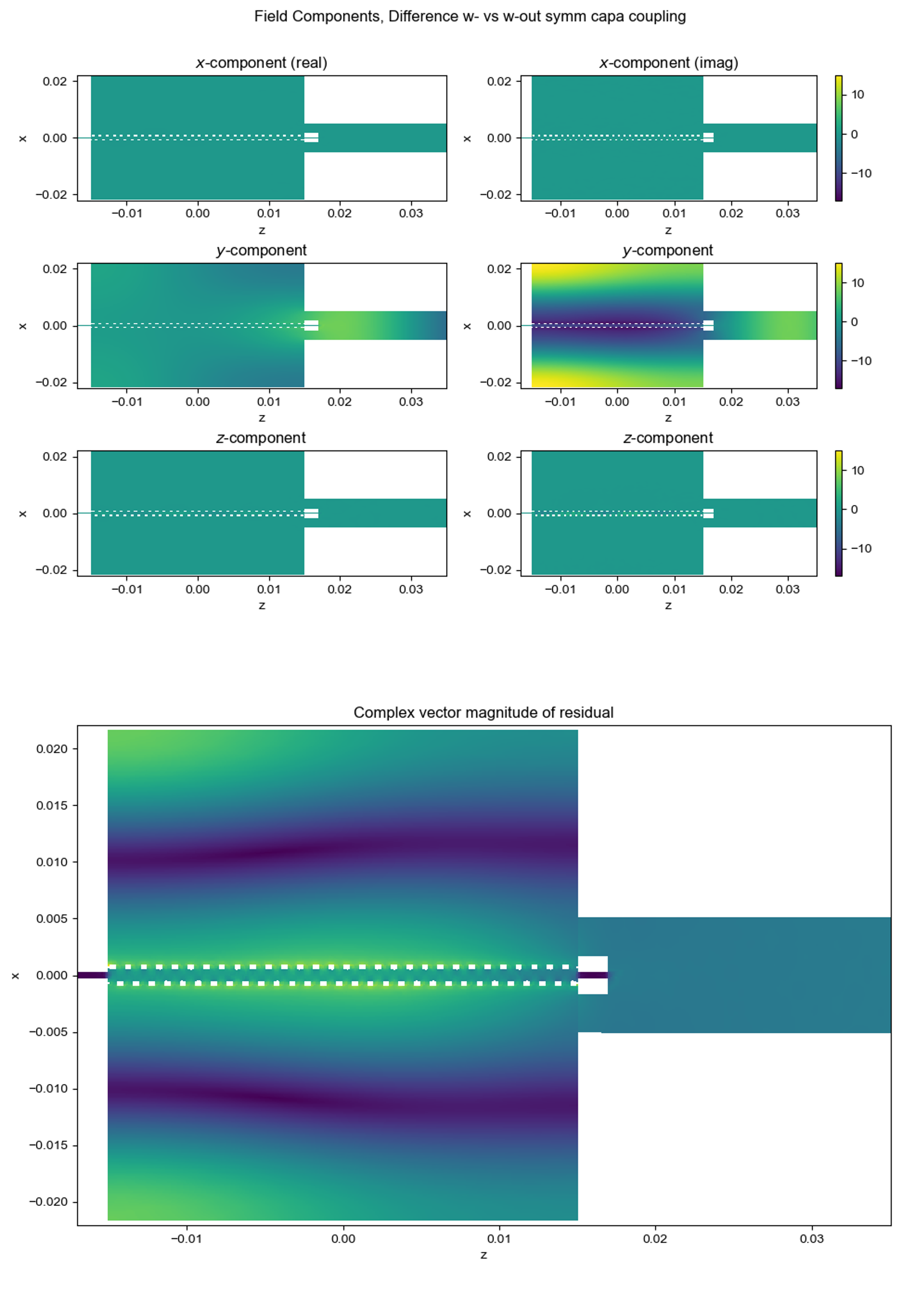}
\caption{Residual magnetic field for the symmetrical capacitive coupling
scheme (fig.~\ref{fig:couplingDesigns}(a)).}\label{fig:diffFigSymCap}
\end{figure*}

\begin{figure*}
\centering
\includegraphics[width=5.5in,height=\textheight,keepaspectratio,alt={Residual
magnetic field for the resonant coupling scheme
(fig.~(b)).}]{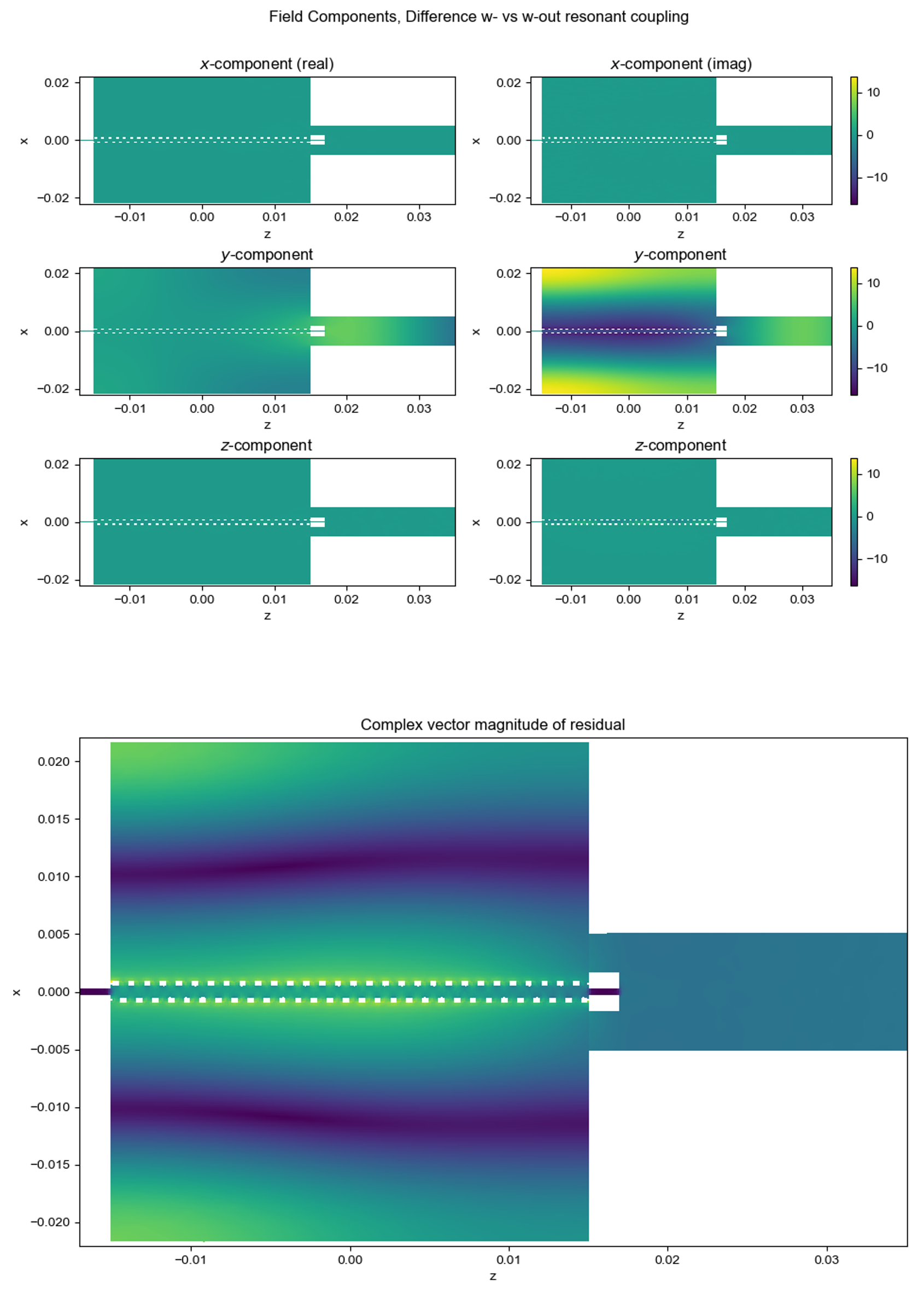}
\caption{Residual magnetic field for the resonant coupling scheme
(fig.~\ref{fig:couplingDesigns}(b)).}\label{fig:diffFigResonant}
\end{figure*}

\begin{figure*}
\centering
\includegraphics[width=5.5in,height=\textheight,keepaspectratio,alt={Residual
magnetic field for the grated symmetrical inductive coupling scheme
(fig.~(c)).}]{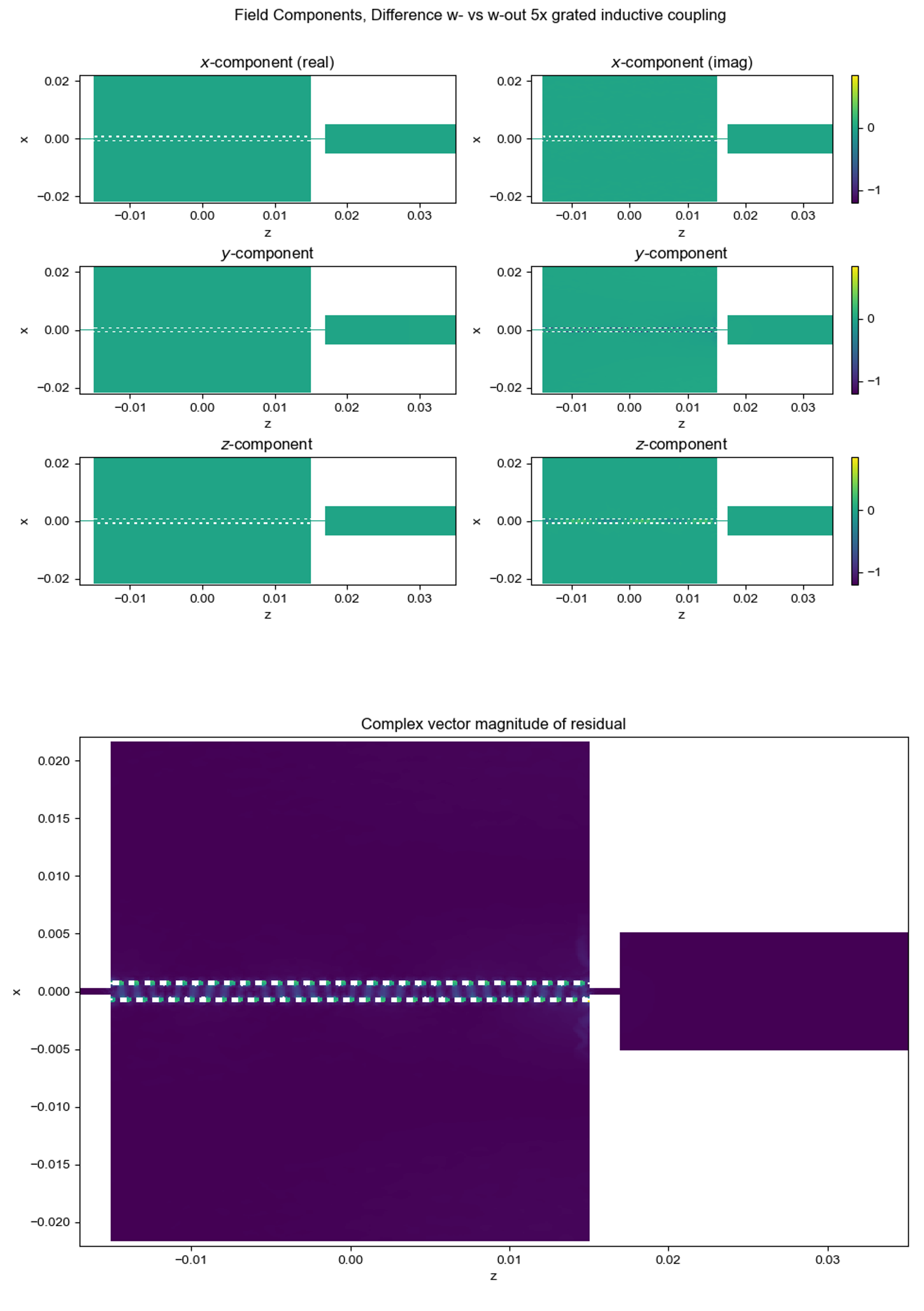}
\caption{Residual magnetic field for the grated symmetrical inductive
coupling scheme
(fig.~\ref{fig:couplingDesigns}(c)).}\label{fig:diffFigGratSymInd}
\end{figure*}

\begin{figure*}
\centering
\includegraphics[width=5.5in,height=\textheight,keepaspectratio,alt={Residual
magnetic field for the symmetrical inductive coupling scheme
(fig.~(d)).}]{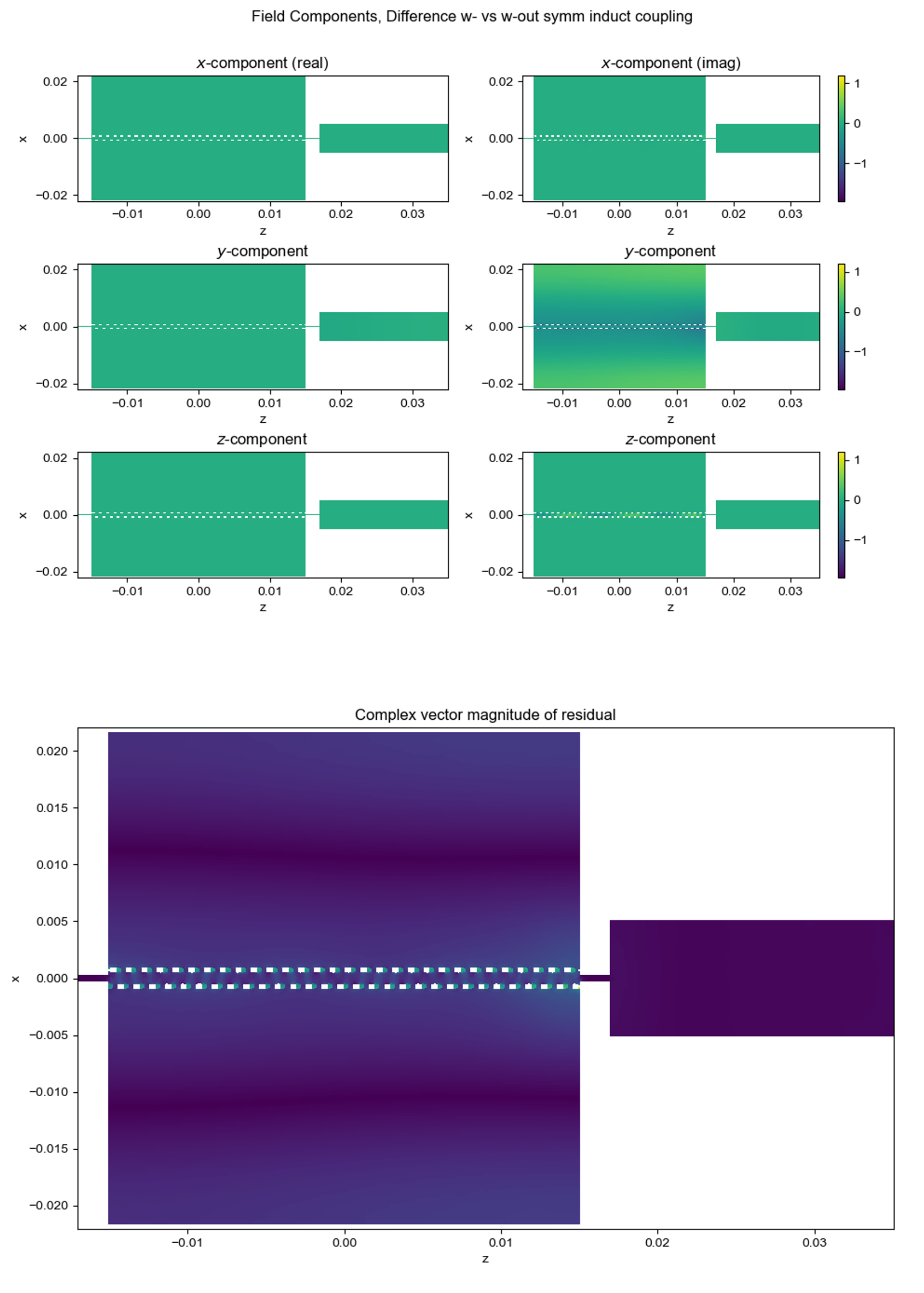}
\caption{Residual magnetic field for the symmetrical inductive coupling
scheme (fig.~\ref{fig:couplingDesigns}(d)).}\label{fig:diffFigSymInd}
\end{figure*}